\documentclass[11pt]{article}
\usepackage[margin=1in]{geometry}
\usepackage[T1]{fontenc}
\usepackage{lmodern}
\usepackage{microtype}
\usepackage{amsmath,amssymb}
\usepackage{booktabs}
\usepackage{graphicx}
\usepackage[table]{xcolor}
\usepackage{enumitem}
\usepackage{caption}
\usepackage{float}
\usepackage{pgfplots}
\pgfplotsset{compat=1.17}
\usepackage[colorlinks=true,linkcolor=blue!50!black,citecolor=blue!50!black,urlcolor=blue!50!black]{hyperref}
\hypersetup{pdftitle={Would It Say That About Any System? Swap Tests Expose Generic Credit in LLM Threat-Model Evaluation},pdfauthor={Samrudh Vandakudari, Pranav Aggarwal}}
\setlist{nosep,leftmargin=*}
\newcommand{\own}{\textsc{own}}
\newcommand{\swap}{\textsc{swap}}

\title{\textbf{Would It Say That About Any System?}\\[4pt]
\large Swap Tests Expose Generic Credit in LLM Threat-Model Evaluation}
\author{Samrudh Vandakudari\\Independent Researcher\\\texttt{samrudhvvandakudri2005@gmail.com} \and Pranav Aggarwal\\Independent Researcher\\\texttt{pranavaggarwal1100@gmail.com}}
\date{}

\begin{document}
\maketitle

\begin{abstract}
\noindent LLM threat-modelling tools are usually scored by \emph{coverage}: the fraction of an expert's threat list that the model reproduces, as decided by an LLM judge. Coverage cannot tell a threat model written for \emph{this} system from one that would fit \emph{any} system. We add three cheap controls to an existing benchmark, ACSE-Eval: a \emph{swap test}, which scores each output against a different system's expert list; a \emph{fixed checklist} of 20 generic STRIDE cloud threats, scored like a model; and two model-free \emph{component templates} that attach canned threats to the system's own components. Lenient coverage, our approximation of common practice, does not reliably separate the checklist from nine frontier and open-weight models: one judge ranks it first of ten, another eighth. Under a strict, component-aware judge, validated on near-miss decoys and in moderate agreement with adjudicated human labels ($\kappa$ 0.44--0.57), every model's swap-discounted specificity beats the checklist's by $+$0.43 to $+$0.68 on 20 pilot systems. Lists that only name the system's components reach most of that margin: on all 100 systems, models beat the better template by $+$0.11 to $+$0.24 and, at an equal 20-threat cap, the strongest single model-free list each judge scored by $+$0.11 to $+$0.17 and $+$0.11 to $+$0.21, every CI above zero. About one expert threat in ten is reached by a model but by none of eight model-free lists pooled (about 135 threats per system), an upper bound on what such lists leave; on the pilot, about half of what models add beyond the checklist and templates is also reached from the system's name alone. On ten CNCF projects, the margin over a component-named cloud-native checklist, not written blind, is not significant after correction. Judges rank models differently, so specificity should test models against baselines, not rank them. We release code, data, human labels and all generations.
\end{abstract}

\section{Introduction}

Threat modelling is one of the security tasks most often proposed for LLM assistance. It is structured and text-heavy, and qualified experts are scarce. A growing set of benchmarks and studies scores LLM threat models against expert references~\cite{acse,tmllm,fiveg1,fiveg2,astride,threatforest,attacktrees}. The usual score is \emph{coverage}: the fraction of expert threats that a judge, human or LLM, finds in the generated list.

Coverage has a blind spot that other generation tasks already know about. Chest X-ray report generators can score well on standard metrics while saying little about the image~\cite{boag,babar}, and natural-language inference models can score well without reading the premise~\cite{poliak,gururangan}. Threat modelling has its own version. Many expert threats are generic: ``overly permissive IAM roles'', ``insufficient audit logging'', ``unencrypted data at rest''. A model or a fixed list that says these things about every system earns coverage on every system, and a benchmark that reports only coverage cannot tell that apart from analysis of the system in front of it.

We propose scoring threat models with the question an expert reviewer would ask: \emph{would it say that about any system?} In practice this means four things.
\begin{enumerate}
\item \textbf{Swap test.} We score each generated threat model against its own system's expert list (\own) and against another system's list (\swap), with the same judge and prompt. The judge never sees which list belongs to the system. Coverage that survives the swap is not evidence of system-specific analysis. We use two partners: a random system and the most similar one.
\item \textbf{Fixed checklist.} A 20-item STRIDE~\cite{shostack} cloud checklist, written once without looking at any system, is scored exactly like a model. Any system-specific method should clear it.
\item \textbf{Component templates.} Two deterministic lists attach templated threats to the system's own components. A component-aware judge gives credit for naming the right component, and these lists show how far naming alone gets.
\item \textbf{Validated judges.} A judge that matches on broad category will credit generic lists. We validate each judge on paraphrases, which should match, and on near-miss decoys, which share an attack type or a component with the reference but not both and should not match~\cite{gardner}.
\end{enumerate}

\paragraph{Contributions.}
\begin{itemize}
\item \textbf{C1 (measurement).} A swap test, a fixed-checklist control and component-template controls. They apply to any benchmark with per-system expert lists and a component-level system description; we test them on two cloud datasets. The cost is two extra judge calls per output, plus one scored list per baseline.
\item \textbf{C2 (finding).} On ACSE-Eval, lenient coverage does not reliably separate a fixed checklist from nine current LLMs. One judge ranks the checklist first of ten and another eighth, within 0.08 of every model (under the primary judge it sits up to 0.19 above some). The expert lists are largely generic: even a strict, component-aware judge credits the checklist with 51--65\% of expert threats.
\item \textbf{C3 (finding).} With a decoy-validated strict judge and swap discounting, all nine models are more system-specific than the checklist under both judges: by $+$0.43 to $+$0.68 on the 20 pilot systems, and by $+$0.41 to $+$0.59 for the six rows run on all 100. That judge agrees only moderately with adjudicated human labels. Templates that only name the system's components reproduce most of the margin (\emph{comp\_stride} removes 59--73\% of it and \emph{checklist\_inst} 41--64\%, over the two judges that scored them), and they match the models' specific share. Models keep a smaller, consistent strict margin over the templates ($+$0.11 to $+$0.24 on 100 systems, two judges) and over the strongest single model-free list at an equal 20-threat cap ($+$0.11 to $+$0.17 over a hand-written per-service library under the second judge, $+$0.11 to $+$0.21 over \emph{comp\_stride}, which did better than \emph{checklist\_inst} under GPT-5.4~mini, every CI above zero). About a fifth to a quarter of their strict coverage is reached by neither the checklist nor a template, and on the pilot about half of that is also reached by the same model given only the system's name. Model rankings change between judges as much as between scoring rules, so specificity is a test against baselines, not a leaderboard.
\item \textbf{C4 (probes).} Coverage is mostly not label-based recall of the benchmark's systems, but much of it is predictable from the system's name. Label anonymisation and a perturbation test point this way; the one post-cutoff case (Higress) is uninformative because its expert list is generic (Section~\ref{sec:cncf}). In the perturbation test, removing or adding a component moves one model's threats with it, as it would move a list that only names components. Planner, self-critique and per-component STRIDE setups do not reliably help.
\end{itemize}

\section{Background and related work}

\paragraph{LLM threat modelling and its evaluation.}
ACSE-Eval~\cite{acse} provides 100 AWS architectures as diagrams-as-code and CDK, each with an expert threat model of 5--11 threats, and scores LLM-generated threat models against them; the paper does not say how generated threats are matched to reference threats. Other work uses STRIDE prompting for 5G and cloud systems~\cite{fiveg1,fiveg2}, attack trees from requirements~\cite{attacktrees}, multi-agent pipelines~\cite{astride,threatforest} and fine-tuning~\cite{tmllm}. CyberThreat-Eval~\cite{cte} benchmarks LLMs on real-world threat \emph{research} (intelligence reports), a different task from design-time threat modelling.

A few works look at the evaluation itself. ThreatCompute~\cite{threatcompute} calibrates its judge on a handful of pairs, and ThreMoLIA~\cite{thremolia} uses deliberately vulnerable applications as an external oracle. Closest to ours, Van Landuyt et al.~\cite{vanlanduyt} compare 56 threat models from six LLM-based threat-elicitation tools with baselines built from 76 human threat models, from novice to expert, on two biometric-authentication cases. They map generated threats to baseline threats automatically by sentence-transformer (ATTACK-BERT) similarity, and find that the tools resemble human threat models only somewhat, recover expert-level threats poorly, and depend about equally on prompting approach and underlying model. Their baselines are human threat models rather than a fixed generic list, and with two cases a swap control would rest on a single pair. As far as we know, no prior work controls for generic credit with a mismatched reference or a fixed baseline.

\paragraph{Input-ablation controls.}
Scoring an output against a mismatched reference, or scoring a system that ignores its input, is a standard sanity check in report generation~\cite{boag,babar}, in NLI (hypothesis-only baselines~\cite{poliak}) and in reading comprehension (question-only and passage-only baselines~\cite{kaushik}). We bring these controls to threat modelling. There the reference lists themselves contain generic items, so the control is needed, not optional.

\paragraph{LLM judges.}
How well an LLM judge agrees with humans depends on how specific its rubric is~\cite{zheng}. Our decoys follow the contrast-set idea~\cite{gardner}: minimal edits that should flip the label.

\section{Method}

\subsection{Data}
\paragraph{ACSE-Eval}~\cite{acse} (CC-BY-SA-4.0) has 100 AWS architectures. Each comes with a \texttt{diagram.py} (diagrams-as-code; median about 4k characters), a CDK implementation and an expert threat model labelled with STRIDE, OWASP, ATT\&CK and CWE. There are 618 threats in all, 5--11 per system. Two security engineers wrote the threat models; the architectures were LLM-assisted. We use the diagram as input. All nine models run on a 20-system pilot, a random sample of the 100 drawn with seed 0 (listed in Appendix~\ref{app:versions}). Six vendor-CLI model rows, the checklist and the two component templates also run on all 100 systems (Section~\ref{par:full100}).

\paragraph{CNCF security assessments} (CC-BY-4.0 documentation). We use 10 cloud-native projects that have both a self-assessment and a separate threat model: Cortex, External Secrets, Guardon, Karmada, Longhorn, NATS, OpenKruise, TiKV, Volcano and Higress. The input is the architecture part of the self-assessment: overview, actors, actions, data flow, assets, trust boundaries, goals and security functions. We remove every section on threats, known issues, non-goals, limitations or incidents, and every link to a threat model or audit. The gold list is the separate threat-model file, transcribed to JSON by Claude~Sonnet~5 with a no-invention instruction and spot-checked against the source (173 threats; 6--58 per project). Sonnet~5 is also one of the evaluated generators, and the transcription was not fully verified (Section~\ref{sec:limits}). Higress's assessment was published after the generators' training cutoffs (September 2026), so we treat it as a single post-cutoff case study. Higress has no separate threat model: its gold list is the threats section of the same self-assessment that supplies the input, so input and gold share authors and wording.

\subsection{Generators, setups and controls}\label{sec:controls}
\paragraph{Models.} We use nine models: Claude Sonnet~5 and Haiku~4.5; GPT-6.1~Sol and GPT-5.4~mini; and Gemini~3.1~Pro, Kimi~K3, Qwen3.8~Max, GLM-5.3 and DeepSeek~V4.1~Flash.

\paragraph{Access.} All nine run through one commercial agent CLI in a read-only, tool-less configuration, so every model sits inside the same wrapper. For CNCF, the agent setups and the all-100 rows we also use each vendor's own CLI (Claude Code, Codex and Antigravity), through which we add Gemini~4 Neon, Carbon and Argon. Rows from different wrappers are reported separately and never pooled (Appendix~\ref{app:access}; model identifiers and access dates in Appendix~\ref{app:versions}). Every setup outputs a ranked JSON list of at most 20 threats, each with a name, components, a description and STRIDE categories.

\paragraph{Setups.} The \emph{single} setup is one prompt. In \emph{planner}, the model first writes an analysis plan (assets, entry points, trust boundaries, attackers) and then follows it. In \emph{critic}, it drafts, reviews its draft for generic, unsupported and missing threats, and revises. In \emph{stride\_comp}, it lists components, runs STRIDE on groups of four components and consolidates; we ran this one only through the vendor CLIs (six model rows).

\paragraph{Controls.} The \emph{fixed checklist} is 20 STRIDE cloud threats (Appendix~\ref{app:checklist}), written from STRIDE and common AWS guidance after seeing only aggregate CWE counts. It never saw a system or an expert list and was not tuned afterwards. In the \emph{name only} control, the model receives only the system's name (for example ``connected vehicle system''). The two \emph{component templates} are deterministic lists built from each system's diagram, with no model. \emph{checklist\_inst} rewrites each of the 20 checklist items with the diagram's matching components and adds an ``Applies to:'' clause naming them, reusing the checklist's exact item names and descriptions. \emph{comp\_stride} attaches canned STRIDE threats to each diagram node, up to 20 threats (17.6 on average). It is cruder: its mapping from AWS services to categories is coarse, its STRIDE templates were hand-written in one pass, and its order (API and edge services first) was not designed for truncation. The templates measure how much strict credit comes from naming the right components rather than analysing them. We added them after the main results, in response to review, and did not tune them afterwards.

\paragraph{Stronger model-free baselines.} Table~\ref{tab:baselines} lists every model-free baseline we use on ACSE-Eval; ``all eight baselines'' in the text means these eight. None of them sees the system's own expert list. The mined baselines (B1, B2) are built with 5-fold cross-validation over the 100 systems, so a system's list comes only from the expert lists of systems in the other four folds. Those folds contain its random swap partner for 81 of the 100 systems. B1 or B2 could then copy the partner's threats, score higher on the swap than they should, and look less specific. We cannot rule this out. Compared with the 19 systems whose partner was held out, B1 and B2 lose 0.09--0.16 of specificity relative to the templates and the per-service library when the partner was in training (for B1 against \emph{comp\_stride}, $-$0.13 with a CI below zero), but $-$0.06 to $+$0.01 relative to the models' mean, every CI including zero. The two estimates differ because the templates and the library themselves shift by about 0.10 between the two subsets, and the models do not. With 19 held-out systems the check can only detect effects of about 0.16 or more for B1 (Appendix~\ref{app:review2}). If the larger estimate is right, the models' margin over B1 ($+$0.24 to $+$0.31) is overstated by about 0.13. We therefore use B1 and B2 mainly in the union, and treat the per-service library B3, which cannot leak, as the strongest single baseline. pytm (Appendix~\ref{app:pytm}) and the CNCF-native lists (Section~\ref{sec:cncf}) are reported separately and are not among the eight.

\begin{table}[t]
\centering\small
\caption{The eight model-free baselines on ACSE-Eval. Scored by: judges that scored the baseline under the strict rule (K: Kimi~K3.1~Pro, the second judge, 100 systems; G: GPT-5.4~mini, direct API, 100 systems; P: the primary judge, 20 pilot systems).}
\label{tab:baselines}
\begin{tabular}{p{0.16\textwidth}p{0.40\textwidth}p{0.23\textwidth}l}
\toprule
Baseline & How it is built & Written blind? & Scored by \\
\midrule
Fixed checklist & 20 STRIDE cloud threats (Appendix~\ref{app:checklist}), the same for every system & Yes (aggregate CWE counts only) & P, K, G \\
\emph{checklist\_inst} & The checklist's 20 items, each naming the diagram's components of the matching kind & Yes (no new threat text) & K, G \\
\emph{comp\_stride} & Canned STRIDE threats per diagram node, round-robin by service category, cap 20 (\texttt{src/template\_baseline.py}) & Not tuned on expert lists, but written after the main results & K, G \\
B1 mined library & Other systems' expert threats grouped by (diagram category, CWE); groups whose category is in this diagram, ranked by frequency, cap 20 (\texttt{src/mined\_baselines.py}) & Built from expert lists; own list excluded (5-fold) & K \\
B2 transfer, $k=1,2,3$ & Expert lists of the $k$ most similar systems (Jaccard of AWS service classes), components remapped to this diagram, cap 20 & As B1 & K \\
B3 per-service library & 94 hand-written threats for 25 diagram categories, retargeted to this system's components, cap 20 (\texttt{src/service\_library.py}) & No: written after we had seen expert threats while labelling & K \\
\bottomrule
\end{tabular}
\end{table}

\paragraph{Input ablations (memorisation probes).} The \emph{no title} input is the diagram with its title, filename, comments and function names removed. The \emph{anonymised} input also turns every node and cluster label into \texttt{<ServiceClass> k} and every variable into \texttt{n<k>}, and empties the edge labels. We map output on anonymised input back to the real labels before judging, so component matching is unaffected. All 100 anonymised diagrams still parse. In 13 of them some domain words survive in AWS service names. In 17 (2 of the 20 pilot systems), renaming variables also renamed a module in an import line (for example \texttt{diagrams.aws.n12}), which removes that import's service category; the class names remain.

\subsection{Judging}\label{sec:judging}
The judge receives two numbered lists, reference threats (name, components, description) and candidate threats, and returns for each reference threat the candidates that cover it. It sees no system description and cannot tell whether the reference belongs to the system that produced the candidates, so \own{} and \swap{} scoring use byte-identical prompts. There are two matching rules (Appendix~\ref{app:prompts}). The \textbf{lenient} rule asks for the same security concern, even if worded differently; this is our approximation of common practice. The \textbf{strict} rule asks two questions in turn. TARGET: does the candidate name one of the reference's components, or the same service in the same role? MECHANISM: is it the same attack or weakness, not just the same broad category? Both must hold.

\paragraph{Judge validation.} For 30 systems we paraphrased half of each expert list and replaced the other half with near-miss decoys that keep the attack but change the component, or keep the component but change the attack. A judge passes if it matches at least 0.9 of paraphrases and at most 0.1 of decoys. The primary judge is GPT-5.4~mini at low reasoning effort, the cheapest judge that passed (strict false-match rates 0.00 and 0.06 for same-attack and same-component decoys). Because it is also a generator, a second validated judge, Kimi~K3.1~Pro without reasoning (0.00 and 0.02), re-scored every strict-rule output of the models in the tables. It shares a family with the Kimi~K3 generator, and we make no rank claims about either judge's own family. The primary judge's route closed before the CNCF runs and the component templates, so those were scored by the second judge and by GPT-5.4~mini through its direct API. The direct-API judge is related to the primary judge, not a rerun of it: the two agree at $\kappa=0.80$ strict and 0.79 lenient on the pilot, and its strict false-match rates are 0.04 and 0.04. The primary judge was decoy-validated only under the strict rule. Appendix~\ref{app:judgeval} gives full validation results, failed judges and endpoint details.

\paragraph{Human labels.} Two annotators labelled the same 120 reference--candidate pairs, answering the strict and the lenient question on a page that showed no judge output. The pairs come from \own{} and \swap{} scoring of model outputs (92) and template outputs (28), half from candidates a judge credited and half from plausible candidates it rejected. We adjudicated jointly the 56 pairs on which the annotators differed on either question. Against the adjudicated labels, strict-rule $\kappa$ is 0.48 [0.32, 0.65] for the primary judge, 0.57 [0.39, 0.74] for the second and 0.44 [0.23, 0.64] for the direct-API judge; the annotators agree with each other at 0.40 [0.23, 0.58]. Before computing the adjudicated labels we fixed a decision rule: with $\kappa$ between 0.4 and 0.6, strict-rule claims are hedged rather than kept as stated or downgraded. In this sample, which over-represents judge-credited pairs, judge errors are mostly over-credit. For model outputs it happens at broadly similar rates on \own{} pairs (0.17--0.28 of the pairs humans reject) and \swap{} pairs (0.16--0.33), so judge errors should move a model's own and swap scores by similar amounts. For template outputs over-credit falls mostly on \own{} pairs (Section~\ref{sec:templates}; Appendix~\ref{app:humanlabels}). We did not compute error-corrected coverage, because the sample was stratified on the judge's decision.

\subsection{Metrics}\label{sec:metrics}
For system $s$ with expert list $G_s$ and generated list $C_s$, own coverage is $\own(s)=|\{g\in G_s:\exists c\in C_s \text{ covering } g\}|/|G_s|$, and $\swap(s)$ is the same quantity computed against the expert list of another system $t$. We use two partners. The \emph{random} partner comes from a fixed random derangement of all 100 ACSE-Eval systems, so most pilot systems' partners lie outside the pilot. The \emph{nearest} partner is the other system with the highest Jaccard similarity of imported AWS service classes (median 0.43). Its import extractor is a regular expression that also counts imports inside comments and strings (24 systems); parsing the code instead would change the nearest partner for 7 of the 100 systems.

\textbf{Specificity} is $\own-\swap_{\text{random}}$, and \textbf{specific share} is specificity$/\own$. Specificity asks how much of the coverage depends on this system's list. The share asks the same thing as a fraction of the list's own coverage, so a short list that covers little can still have a high share.

The \textbf{coverage decomposition} asks a different question: which expert threats does no model-free list reach? Each expert threat a model covers on its own system is \emph{generic} if the fixed checklist also covers it, \emph{naming} if a component template does but the checklist does not, and \emph{beyond} otherwise. The three parts sum to \own. A threat can be specific, in that it is lost under a swap, and still be reached by a template. On the pilot we further split \emph{beyond} by whether the same model, given only the system's name (Section~\ref{sec:nameonly}), also covers the threat.

To control for length, $\own@k$ uses only the top-$k$ ranked candidates with $k=|G_s|$. For \textbf{specificity@$k$}, each output is cut once to its top $|G_s|$ candidates, and the same cut list is scored against the own and the swapped list, so both sides compare identical candidates.

Because random partners come from all 100 systems, a pilot system's own and swapped lists come from different pools that may differ in how easy they are to cover. A fixed list, which is not specific to any system, measures that difference directly, so we headline model-minus-checklist specificity (Table~\ref{tab:paired}), which partly cancels it.

We report means over systems with 95\% percentile-bootstrap confidence intervals (4,000 resamples), paired by system. These CIs cover variation across systems, not judge noise, and judge noise is not small. The same judge model behind two endpoints agrees on 95\% of decisions, yet its per-output specificity differs between the endpoints with a standard deviation of 0.14, row means over the same systems differ by $-$0.05 to $+$0.06, and one pilot specificity difference came out at $+$0.12 under one endpoint and $+$0.01 under the other (Appendices~\ref{app:pilot} and~\ref{app:review2}). That matters for small setup-versus-setup and model-versus-model differences, not for the model-versus-checklist margins. For the margins over the templates we also resample which of our two judges scores each system. This captures the choice between two fixed judges, not repeated draws from one (Appendix~\ref{app:review2}).

\subsection{Hypotheses (fixed before data collection)}
\begin{itemize}
\item \textbf{H1}: \swap{} coverage is positive and a substantial fraction of \own{} coverage.
\item \textbf{H2}: model rankings by \own{} differ from rankings by specificity (Kendall $\tau<0.8$ or a change of top-1).
\item \textbf{H3}: planner and critic setups raise \own{} more than they raise specificity.
\end{itemize}

\section{Results}

\subsection{Lenient coverage barely separates a fixed checklist from models}\label{sec:res-lenient}
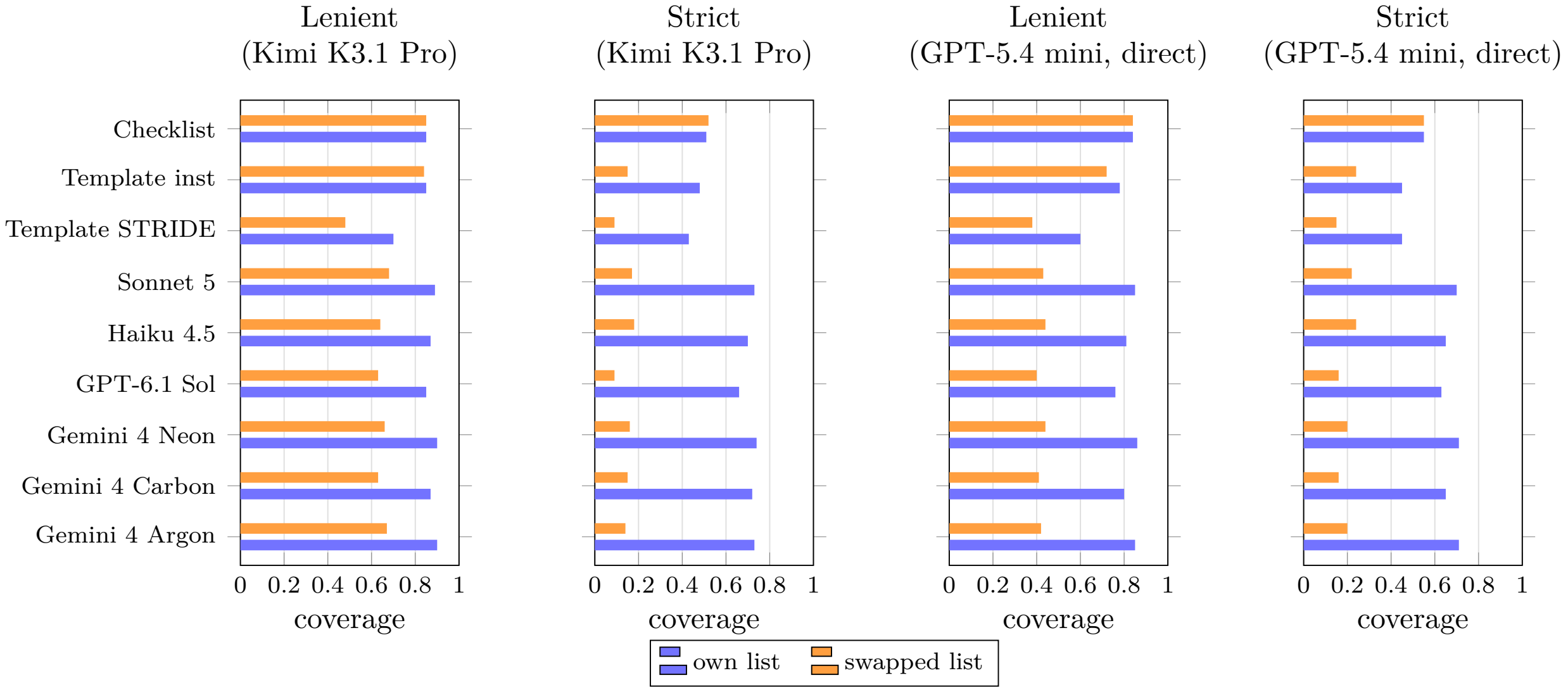
\begin{figure}[t]
\centering
\resizebox{\textwidth}{!}{%
\begin{tikzpicture}
\pgfplotsset{
  every axis/.style={
    xbar, width=0.25\textwidth, height=7cm, xmin=0, xmax=1, bar width=3.5pt,
    symbolic y coords={Gemini 4 Argon,Gemini 4 Carbon,Gemini 4 Neon,GPT-6.1 Sol,Haiku 4.5,Sonnet 5,Template STRIDE,Template inst,Checklist},
    ytick={Gemini 4 Argon,Gemini 4 Carbon,Gemini 4 Neon,GPT-6.1 Sol,Haiku 4.5,Sonnet 5,Template STRIDE,Template inst,Checklist}, y tick label style={font=\scriptsize}, x tick label style={font=\scriptsize},
    enlarge y limits=0.07, xlabel style={font=\small}, title style={font=\small, align=center}, xmajorgrids, grid style={gray!25}}}
\begin{axis}[title={Lenient\\(Kimi K3.1 Pro)}, xlabel={coverage}]
\addplot[fill=blue!55, draw=none] coordinates {(0.85,Checklist) (0.85,Template inst) (0.70,Template STRIDE) (0.89,Sonnet 5) (0.87,Haiku 4.5) (0.85,GPT-6.1 Sol) (0.90,Gemini 4 Neon) (0.87,Gemini 4 Carbon) (0.90,Gemini 4 Argon)};
\addplot[fill=orange!75, draw=none] coordinates {(0.85,Checklist) (0.84,Template inst) (0.48,Template STRIDE) (0.68,Sonnet 5) (0.64,Haiku 4.5) (0.63,GPT-6.1 Sol) (0.66,Gemini 4 Neon) (0.63,Gemini 4 Carbon) (0.67,Gemini 4 Argon)};
\end{axis}
\begin{axis}[title={Strict\\(Kimi K3.1 Pro)}, xlabel={coverage}, xshift=0.25\textwidth, yticklabels={}, legend style={font=\scriptsize, at={(1.05,-0.16)}, anchor=north, legend columns=2, /tikz/every even column/.append style={column sep=8pt}}]
\addplot[fill=blue!55, draw=none] coordinates {(0.51,Checklist) (0.48,Template inst) (0.43,Template STRIDE) (0.73,Sonnet 5) (0.70,Haiku 4.5) (0.66,GPT-6.1 Sol) (0.74,Gemini 4 Neon) (0.72,Gemini 4 Carbon) (0.73,Gemini 4 Argon)};
\addplot[fill=orange!75, draw=none] coordinates {(0.52,Checklist) (0.15,Template inst) (0.09,Template STRIDE) (0.17,Sonnet 5) (0.18,Haiku 4.5) (0.09,GPT-6.1 Sol) (0.16,Gemini 4 Neon) (0.15,Gemini 4 Carbon) (0.14,Gemini 4 Argon)};
\legend{own list, swapped list}
\end{axis}
\begin{axis}[title={Lenient\\(GPT-5.4 mini, direct)}, xlabel={coverage}, xshift=0.50\textwidth, yticklabels={}]
\addplot[fill=blue!55, draw=none] coordinates {(0.84,Checklist) (0.78,Template inst) (0.60,Template STRIDE) (0.85,Sonnet 5) (0.81,Haiku 4.5) (0.76,GPT-6.1 Sol) (0.86,Gemini 4 Neon) (0.80,Gemini 4 Carbon) (0.85,Gemini 4 Argon)};
\addplot[fill=orange!75, draw=none] coordinates {(0.84,Checklist) (0.72,Template inst) (0.38,Template STRIDE) (0.43,Sonnet 5) (0.44,Haiku 4.5) (0.40,GPT-6.1 Sol) (0.44,Gemini 4 Neon) (0.41,Gemini 4 Carbon) (0.42,Gemini 4 Argon)};
\end{axis}
\begin{axis}[title={Strict\\(GPT-5.4 mini, direct)}, xlabel={coverage}, xshift=0.75\textwidth, yticklabels={}]
\addplot[fill=blue!55, draw=none] coordinates {(0.55,Checklist) (0.45,Template inst) (0.45,Template STRIDE) (0.70,Sonnet 5) (0.65,Haiku 4.5) (0.63,GPT-6.1 Sol) (0.71,Gemini 4 Neon) (0.65,Gemini 4 Carbon) (0.71,Gemini 4 Argon)};
\addplot[fill=orange!75, draw=none] coordinates {(0.55,Checklist) (0.24,Template inst) (0.15,Template STRIDE) (0.22,Sonnet 5) (0.24,Haiku 4.5) (0.16,GPT-6.1 Sol) (0.20,Gemini 4 Neon) (0.16,Gemini 4 Carbon) (0.20,Gemini 4 Argon)};
\end{axis}
\end{tikzpicture}}
\caption{Own vs swapped-list coverage on all 100 ACSE-Eval systems, under both rules and both judges: the fixed checklist, the two model-free component templates (\emph{Template inst} = \emph{checklist\_inst}, \emph{Template STRIDE} = \emph{comp\_stride}) and the six model rows run on all 100 systems (Sonnet~5 and Haiku~4.5 through Claude Code, GPT-6.1 Sol through Codex, Gemini~4 through Antigravity). Under the lenient rule the checklist matches the models on its own list and keeps all of it after a swap. Under the strict rule the swap removes the checklist's advantage, but the templates, which know only the component names, also lose much of their coverage when swapped. Data: \texttt{out/fig1.md}; the nine-model pilot is in Figure~\ref{fig:pilot}.}
\label{fig:main}
\end{figure}

Table~\ref{tab:main} gives coverage under both rules on the pilot. Figure~\ref{fig:main} shows the same comparison on all 100 systems for the six rows run there, with both judges and the two templates (the pilot figure is in Appendix~\ref{app:pilotfig}).

Under the lenient rule, the checklist covers 0.91 of each system's expert list, more than any model (0.72--0.89). Paired over systems (Table~\ref{tab:paired}), five of nine models are significantly \emph{below} the checklist, and none is significantly above it. The checklist covers a randomly swapped system's list just as well (0.90), yet it would top a lenient leaderboard under this judge. Under the second judge it ranks eighth of ten, within 0.08 of every model, with two models just significantly above it and one below (Section~\ref{sec:judgedep}). Neither judge puts the models reliably above a list that ignores its input.

The checklist's zero specificity is expected, not a finding. Over a full permutation of systems, a fixed list's mean swap coverage equals its own coverage in expectation, up to judge noise. On all 100 systems under the second judge the two are 0.85 and 0.85 lenient, and 0.51 and 0.52 strict; each swapped list is scored in a separate call, so the 0.01 gap is judge variation. Reusing one cached score per checklist--reference pair (the own-list judgment, with no new calls) makes them equal exactly (0.512 and 0.512) and moves every model's specificity margin over the checklist by 0.005 or less (\texttt{out/checklist\_cached.md}). The row is a check that the swap test reports zero for a list that ignores its input. On the 20-system pilot, 17 of the 20 random partners lie outside the pilot, so there the checklist's own and swap scores use different reference lists and differ slightly.

\begin{table}[t]
\centering\small
\caption{Coverage of the system's own expert list vs a swapped list. ACSE-Eval, 20 systems, single prompt, diagram input. L = lenient, S = strict. Share = (own $-$ swap)/own. \#thr = mean list length.}
\label{tab:main}
\resizebox{\textwidth}{!}{%
\begin{tabular}{lrrrrrrrrr}
\toprule
& & \multicolumn{3}{c}{Lenient} & \multicolumn{5}{c}{Strict} \\
\cmidrule(lr){3-5}\cmidrule(lr){6-10}
Generator & \#thr & Own & Swap & Share & Own & Swap (rand) & Swap (near) & Share & Own@$k$ \\
\midrule
\textit{Fixed checklist} & 20.0 & \textbf{0.91} & 0.90 & 0.01 & 0.65 & 0.66 & 0.69 & $-$0.01 & 0.34 \\
\midrule
Claude Sonnet 5 & 17.4 & 0.87 & 0.43 & 0.50 & 0.72 & 0.24 & 0.34 & 0.66 & 0.44 \\
GPT-6.1 Sol & 16.2 & 0.83 & 0.41 & 0.50 & 0.62 & 0.14 & 0.29 & 0.77 & 0.33 \\
Gemini 3.1 Pro & 10.8 & 0.72 & 0.27 & \textbf{0.62} & 0.61 & 0.12 & 0.23 & \textbf{0.80} & 0.42 \\
Kimi K3 & 18.4 & 0.87 & 0.53 & 0.39 & 0.77 & 0.25 & 0.40 & 0.68 & 0.40 \\
Qwen3.8 Max & 19.9 & 0.84 & 0.54 & 0.35 & 0.73 & 0.27 & 0.44 & 0.63 & 0.38 \\
GLM-5.3 & 17.9 & 0.84 & 0.46 & 0.46 & \textbf{0.79} & 0.23 & 0.36 & 0.71 & 0.45 \\
DeepSeek V4.1 Flash & 19.6 & 0.89 & 0.52 & 0.42 & 0.76 & 0.23 & 0.40 & 0.70 & 0.40 \\
GPT-5.4 mini & 12.4 & 0.74 & 0.40 & 0.46 & 0.63 & 0.20 & 0.29 & 0.68 & \textbf{0.46} \\
Claude Haiku 4.5 & 20.0 & 0.80 & 0.52 & 0.34 & 0.72 & 0.26 & 0.39 & 0.64 & 0.31 \\
\bottomrule
\end{tabular}}
\end{table}

\paragraph{ACSE-Eval's expert lists are largely generic.}
Even under the strict, component-aware rule, the checklist covers 0.65 of expert threats. That puts it seventh of ten, above GPT-6.1~Sol, Gemini~3.1~Pro and GPT-5.4~mini. Under the second judge it covers 0.54 (last of ten), and 0.51 on all 100 systems. The expert lists contain many threats such as ``overly permissive IAM roles'' or ``insufficient logging'' whose component (IAM, CloudWatch) appears in nearly every AWS system, and a list that names those components gets credit on most systems.

\subsection{The swap test separates models from the checklist (H1)}
Every model loses coverage when scored against another system's list. The checklist, in expectation, does not (Section~\ref{sec:res-lenient}). Under the lenient rule, models keep 38--66\% of their own coverage after a random swap (share 0.34--0.62), so H1 holds: much of what lenient coverage credits is not specific to the system. Under the strict rule they keep only 20--37\% (share 0.63--0.80). Paired over systems, every model's strict specificity beats the checklist's by +0.43 to +0.57 under the primary judge and +0.53 to +0.68 under the second (Section~\ref{sec:judgedep}), and all nine CIs exclude zero (Table~\ref{tab:paired}). Most of this margin, though, is also earned by the component templates: 59--73\% of it by \emph{comp\_stride} and 41--64\% by \emph{checklist\_inst}, under the two judges that scored them (Section~\ref{sec:templates}).

\paragraph{Length control.} Long lists could earn swap-robust credit just by being long. With specificity@$k$ (Section~\ref{sec:metrics}), every model still beats the checklist under the strict rule, by $+$0.19 to $+$0.37 under the primary judge and $+$0.30 to $+$0.48 under the second, every CI above zero (20 pilot systems). Under the lenient rule the gap shrinks to $+$0.17 to $+$0.39 (primary; two CIs reach zero) and $-$0.01 to $+$0.28 (second; six of nine CIs include zero). On all 100 systems we also cut each list to its first $k$ threats (second judge, strict; \texttt{out/budget\_curves.md}). The ordering holds at every budget: specificity at $k=5$, 10, 15 and 20 is 0.28, 0.42, 0.54 and 0.57 for Sonnet~5, against 0.19, 0.30, 0.37 and 0.41 for the per-service library, 0.14, 0.25, 0.31 and 0.35 for \emph{comp\_stride}, and $-$0.00 to $-$0.01 for the fixed checklist. At $k=5$ the gap to the library is small for the weakest model row (Haiku~4.5: 0.21 against 0.19).

\paragraph{The nearest-neighbour swap is harder.}
Against the most similar other system, swap coverage is 0.23--0.44, against 0.12--0.27 for a random one. About half of each model's strict own coverage (38--60\%) is also earned on a different but similar architecture. Some of this is legitimate, since similar systems face similar threats. It shows that ``system-specific'' is a matter of degree, and that benchmarks should say which baseline specificity is measured against.

\begin{table}[t]
\centering\small
\caption{Model minus fixed checklist, paired over 20 systems: mean and 95\% bootstrap CI. Specificity = own $-$ swap (random).}
\label{tab:paired}
\begin{tabular}{lccc}
\toprule
Generator & $\Delta$ own (lenient) & $\Delta$ own (strict) & $\Delta$ specificity (strict) \\
\midrule
Claude Sonnet 5 & $-$0.04 [$-$0.10, +0.02] & +0.07 [$-$0.06, +0.19] & +0.48 [+0.34, +0.61] \\
GPT-6.1 Sol & $-$0.08 [$-$0.16, $-$0.01] & $-$0.04 [$-$0.15, +0.09] & +0.48 [+0.33, +0.63] \\
Gemini 3.1 Pro & $-$0.19 [$-$0.26, $-$0.12] & $-$0.04 [$-$0.17, +0.08] & +0.49 [+0.33, +0.65] \\
Kimi K3 & $-$0.03 [$-$0.10, +0.03] & +0.12 [$-$0.00, +0.24] & +0.53 [+0.36, +0.68] \\
Qwen3.8 Max & $-$0.07 [$-$0.12, $-$0.03] & +0.08 [$-$0.02, +0.19] & +0.47 [+0.34, +0.59] \\
GLM-5.3 & $-$0.07 [$-$0.14, +0.00] & +0.14 [+0.01, +0.27] & +0.57 [+0.40, +0.72] \\
DeepSeek V4.1 Flash & $-$0.02 [$-$0.08, +0.05] & +0.11 [$-$0.02, +0.24] & +0.54 [+0.36, +0.70] \\
GPT-5.4 mini & $-$0.17 [$-$0.22, $-$0.11] & $-$0.02 [$-$0.15, +0.10] & +0.43 [+0.28, +0.57] \\
Claude Haiku 4.5 & $-$0.11 [$-$0.17, $-$0.05] & +0.07 [$-$0.04, +0.18] & +0.46 [+0.29, +0.62] \\
\bottomrule
\end{tabular}
\end{table}

\subsection{Naming components alone can earn much of the strict margin}\label{sec:templates}
The strict rule requires the reference's component, so a list that names every component in the diagram can earn swap-robust strict credit without analysing anything. We tested this with the two component templates (Section~\ref{sec:controls}), scored on all 100 systems by the second judge and by the direct-API GPT-5.4~mini (Section~\ref{sec:judging}). Table~\ref{tab:templates} shows the six vendor-CLI rows, the only model rows run on all 100 systems; the nine pilot models are in the text. Every comparison pairs outputs scored by the same judge. The direct-API GPT-5.4~mini also re-scored the nine pilot models' outputs, so no model is compared with a template scored by a different judge.

\paragraph{Specific share does not separate templates from models.} Under the strict rule, \emph{comp\_stride} has a specific share of 0.80 (second judge) and 0.66 (GPT-5.4~mini). The six model rows have 0.74--0.86 and 0.64--0.75, and the nine pilot models 0.68--0.80 and 0.59--0.77. \emph{checklist\_inst} has 0.68 and 0.46. Losing coverage under a swap is necessary but not sufficient evidence of analysis: naming the system's components is enough to pass.

\paragraph{Models keep a smaller but consistent margin.} Paired over 100 systems, every row's strict specificity beats \emph{comp\_stride}'s by $+$0.11 to $+$0.24 and \emph{checklist\_inst}'s by $+$0.19 to $+$0.30, with every CI above zero under both judges. All 12 margins stay above zero when each resampled system is also scored by a randomly chosen one of the two judges (Appendix~\ref{app:review2}). Over the fixed checklist the same rows gain $+$0.41 to $+$0.59 (both judges), so \emph{comp\_stride} removes 59--73\% of that and \emph{checklist\_inst} 41--64\% (41--51\% under GPT-5.4~mini). On the pilot, the nine models beat \emph{comp\_stride} by $+$0.13 to $+$0.28 (every CI above zero, both judges) and \emph{checklist\_inst} by $+$0.10 to $+$0.25 (five of 18 CIs include zero).

Under a length control the comparison with the templates is inconclusive, because it depends on how the template is ordered. \emph{comp\_stride}'s strict specificity@$k$ is 0.16 under both judges, below every pilot model (0.20--0.39), but its order was not designed for truncation. Random orders give 0.11--0.15 on average over 20 orders (0.06--0.21 for single orders), and ordering by how often each STRIDE category appears in the other systems' expert lists gives 0.17. An oracle order chosen with the system's own expert list reaches 0.37--0.40, so a better-ordered template could match the models on this measure.

\paragraph{What models add.} Under the strict rule, 0.37--0.45 of the expert list is covered by both the model and the fixed checklist, another 0.10--0.13 by the model and a template, and 0.13--0.19 by the model alone. That last part is 20--26\% of the model's own coverage under both judges (pilot models: 0.11--0.19). The split is by overlap, not by how the model reached a threat. \emph{Beyond} is therefore a lower bound on what the model found by analysis, since it may also have reasoned its way to a generic or naming threat. It is an upper bound on what model-free lists leave to analysis, since a stronger list would shrink it (Section~\ref{sec:limits}). Part of it is also reached without the design. On the 20 pilot systems, about half of \emph{beyond} (0.03--0.12 of the expert list, under both judges) is also covered when the same model sees only the system's name, which leaves 0.03--0.12 that the name-only run did not reach. Against the union of all nine models' name-only outputs, 0.00--0.04 remains, though a union of nine lists overstates what one name-only run gives. Under the lenient rule 0.00--0.03 remains (second judge). The three baselines together cover 0.67--0.68 of the expert list (0.68--0.71 on the pilot). For scale, \emph{comp\_stride} on its own covers 0.08 [0.06, 0.10] of the expert list that neither other baseline reaches, so a model adds about twice what one more templated list of similar length adds. Under the lenient rule, models add only 0.05--0.08 beyond the baselines, whose union covers 0.88--0.89.

\paragraph{One system, item by item.} Figure~\ref{fig:example} shows the eight expert threats of \texttt{aws-ai-chat-bot} and who reaches each. Sonnet~5 covers six. The fixed checklist and templates already reach four of those, the mined and per-service lists a fifth, and one threat (token exposure in client-side storage) is reached by the model alone.

\begin{figure}[!htb]
\centering\small
\begin{tabular}{rlp{0.42\textwidth}}
\toprule
& Expert threat (\texttt{aws-ai-chat-bot}) & Reached by (strict, second judge)\\
\midrule
1 & Unauthorized access to knowledge-base S3 bucket & \cellcolor{blue!15}Sonnet~5; templates; library \\
2 & Token exposure in client-side storage & \cellcolor{green!30}Sonnet~5 only (\emph{beyond}) \\
3 & PII exposure through AI responses & \cellcolor{blue!15}Sonnet~5; mined library (B1) \\
4 & Code execution via user input & \cellcolor{gray!25}Sonnet~5; fixed checklist; templates; library (\emph{generic}) \\
5 & Insecure authentication flow & \cellcolor{gray!25}Sonnet~5; fixed checklist; templates; library (\emph{generic}) \\
6 & Vector database query injection & \cellcolor{red!15}neither Sonnet~5 nor any baseline (\emph{missed}) \\
7 & Insecure network configuration & \cellcolor{gray!25}Sonnet~5; fixed checklist; templates; library (\emph{generic}) \\
8 & Insufficient logging and monitoring & \cellcolor{red!15}fixed checklist only; not Sonnet~5 (\emph{missed}) \\
\bottomrule
\end{tabular}
\caption{A worked example (system chosen for its short list and mix of outcomes, not at random). Grey: reached by the fixed checklist (generic). Blue: not by the checklist but by a template, a mined list or the per-service library. Green: reached by the model and by no baseline. Red: missed by the model.}
\label{fig:example}
\end{figure}

\paragraph{A stronger model-free list: a per-service library.} We wrote one, \emph{B3}: one to five threats for each of 25 diagram categories (94 threats), retargeted to the system's own components, ordered by how many components of each category the diagram has, and capped at 20. We wrote it once from general AWS guidance and did not tune it on expert lists, but we had seen individual expert threats while labelling pairs, so it is not fully blind. On all 100 systems, under the strict rule and the second judge, B3 covers 0.49 of the expert list, with specificity 0.41 and specific share 0.84. That is above both templates (0.33 and 0.35) and above B1, the library mined from other systems' lists (0.28, which leakage may depress; Section~\ref{sec:controls}). Models still beat it, by $+$0.11 to $+$0.17 in specificity (every CI above zero) and $+$0.17 to $+$0.25 in \own{} coverage, for the six vendor-CLI rows. Adding B3 to the union of the earlier baselines raises the union's coverage from 0.75 to 0.78 of the expert list. Against all eight baselines (Table~\ref{tab:baselines}), the models' \emph{beyond} share is 0.09--0.12 (second judge only).

\paragraph{Equal budget.} The union of all eight baselines has about 135 threats per system, against a model's 20 or fewer, so we also compared lists under a common cap of up to 20 threats, cut from full-list judgments after judging (Appendix~\ref{app:review2}). The fairest comparison is with the best single list, which under the second judge is B3 at every budget we tried. Cutting every list to its first $k$ threats after judging, models beat B3 by $+$0.11 to $+$0.17 at $k=20$, $+$0.10 to $+$0.19 at 15, $+$0.05 to $+$0.17 at 10 and $+$0.02 to $+$0.14 at 5, with CIs above zero for 6, 6, 5 and 5 of the six rows. Under GPT-5.4~mini, which did not score B3, the best single list is \emph{comp\_stride} and the margins are $+$0.05 to $+$0.23, every CI above zero. A 20-threat list drawn in turn from all eight baselines is weaker than B3 alone (specificity $+$0.23 against $+$0.41), and the models beat it by $+$0.29 to $+$0.35 (second judge; $+$0.31 to $+$0.41 for the three-baseline cap under GPT-5.4~mini). Against that capped union, 0.34--0.39 of the expert list is reached by the model alone, against 0.09--0.12 for the full union. How much a model adds beyond model-free lists therefore depends heavily on how many baseline threats are allowed, and on which ones.

\paragraph{A rule-based tool is weaker still.} OWASP pytm, run on each diagram after a mechanical conversion, covers 0.06 of the expert lists strictly, below both templates, and the six model rows beat it by $+$0.36 to $+$0.53 in specificity (Appendix~\ref{app:pytm}).

\paragraph{The margin does not depend on the swap partner.} Re-drawing the random partner with three more seeds moves specificity by about $\pm$0.03, and Sonnet~5's margin over \emph{comp\_stride} stays at $+$0.22 to $+$0.26, every CI above zero (Appendix~\ref{app:swapseeds}).

\paragraph{Human labels qualify this.} Among the pairs that humans reject, the second and direct-API judges credit 3 and 6 of the 10 template \own{} pairs, more often than model \own{} pairs (4 of 18 and 2 of 12; Appendix~\ref{app:humanlabels}), but only 0 and 1 of the 10 template \swap{} pairs. Seen from the other side, humans reject 3 of the 6 and 6 of the 9 template \own{} pairs that these judges credit, but 0 of 3 and 1 of 4 template \swap{} pairs (Appendix~\ref{app:review2}). Both views suggest that the judges inflate template specificity, not just template coverage, so for templates the assumption that judge errors cancel in the swap test does not hold. For model outputs the over-credit rates on own and swap pairs are similar (own 4/18 and 2/12, swap 5/31 and 6/21). If template specificity is inflated, naming alone earns less of the margin than our numbers say. But the labelled pairs were drawn half credited and half rejected, pooled across own and swap, and each of these cells holds 3 to 10 pairs, so this is indicative only. The direct-API judge's strict $\kappa$ on template pairs alone is 0.34 [0.01, 0.66], below the 0.4 threshold of our decision rule, and the GPT-5.4~mini half of Table~\ref{tab:templates} rests on it.

\paragraph{Under the lenient rule the judges disagree.} Over \emph{comp\_stride}, the six rows gain $+$0.14 to $+$0.21 in lenient specificity under GPT-5.4~mini (every CI above zero) but $-$0.01 to $+$0.02 under the second judge (every CI includes zero).

So under a strict, component-aware judge, current models are more specific than any model-free list we built, but by about one expert threat in six, not by the margin a fixed checklist suggests. On the pilot, about half of that one in six is also reached from the system's name alone. More than half of what separates the models from the checklist is reached by lists that only name the system's components.

\begin{table}[t]
\centering\small
\caption{Strict rule, all 100 systems: six vendor-CLI model rows against the fixed checklist and the two component templates. Share = specific share. $\Delta$ = paired difference in specificity (model minus baseline), mean and 95\% bootstrap CI. Beyond = fraction of the expert list covered by the model and by none of the three baselines.}
\label{tab:templates}
\setlength{\tabcolsep}{4pt}
\begin{tabular}{lccccc}
\toprule
Row & own & share & $\Delta$ vs \emph{checklist\_inst} & $\Delta$ vs \emph{comp\_stride} & beyond \\
\midrule
\multicolumn{6}{l}{\emph{Second judge (Kimi K3.1 Pro)}} \\
Sonnet 5 (Claude Code) & 0.73 & 0.77 & +0.24 [+0.16, +0.32] & +0.22 [+0.17, +0.28] & 0.18 \\
Haiku 4.5 (Claude Code) & 0.70 & 0.74 & +0.19 [+0.11, +0.27] & +0.18 [+0.11, +0.24] & 0.16 \\
GPT-6.1 Sol (Codex) & 0.66 & 0.86 & +0.24 [+0.17, +0.31] & +0.22 [+0.17, +0.28] & 0.17 \\
Gemini 4 Neon (Antigravity) & 0.74 & 0.78 & +0.25 [+0.18, +0.33] & +0.24 [+0.18, +0.29] & 0.19 \\
Gemini 4 Carbon (Antigravity) & 0.72 & 0.79 & +0.24 [+0.17, +0.31] & +0.22 [+0.16, +0.28] & 0.19 \\
Gemini 4 Argon (Antigravity) & 0.73 & 0.81 & +0.25 [+0.18, +0.33] & +0.24 [+0.18, +0.30] & 0.19 \\
Fixed checklist & 0.51 & $-$0.01 & & & \\
\emph{checklist\_inst} & 0.48 & 0.68 & & & \\
\emph{comp\_stride} & 0.43 & 0.80 & & & \\
\midrule
\multicolumn{6}{l}{\emph{GPT-5.4 mini, direct API}} \\
Sonnet 5 (Claude Code) & 0.70 & 0.69 & +0.27 [+0.20, +0.35] & +0.18 [+0.12, +0.24] & 0.17 \\
Haiku 4.5 (Claude Code) & 0.65 & 0.64 & +0.20 [+0.13, +0.27] & +0.11 [+0.05, +0.17] & 0.13 \\
GPT-6.1 Sol (Codex) & 0.63 & 0.75 & +0.27 [+0.19, +0.34] & +0.17 [+0.11, +0.23] & 0.15 \\
Gemini 4 Neon (Antigravity) & 0.71 & 0.72 & +0.30 [+0.23, +0.37] & +0.21 [+0.15, +0.27] & 0.15 \\
Gemini 4 Carbon (Antigravity) & 0.65 & 0.75 & +0.28 [+0.21, +0.36] & +0.19 [+0.13, +0.25] & 0.16 \\
Gemini 4 Argon (Antigravity) & 0.71 & 0.72 & +0.30 [+0.23, +0.37] & +0.21 [+0.14, +0.28] & 0.18 \\
Fixed checklist & 0.55 & 0.00 & & & \\
\emph{checklist\_inst} & 0.45 & 0.46 & & & \\
\emph{comp\_stride} & 0.45 & 0.66 & & & \\
\bottomrule
\end{tabular}
\end{table}

\subsection{Model rankings are not stable (H2)}
Across the nine models, the lenient-own ranking agrees only moderately with the strict-own ranking ($\tau=0.56$) and with the strict-specificity ranking ($\tau=0.50$). The top model changes from DeepSeek~V4.1~Flash (lenient own) to GLM-5.3 (strict own and specificity). Specificity against the nearest partner agrees with strict own at only $\tau=0.22$. Even within one rule, own coverage and specificity rank the models differently: strict $\tau=0.39$ (primary judge) and 0.56 (second judge), lenient 0.00 and $-$0.33 (\texttt{out/review\_stats.md}).

H2 holds on both criteria as stated, but we cannot attribute the change to the scoring rule. The two judges agree on the strict-own ranking at the same $\tau$ (0.56) as the two rules do, and on specificity only at $\tau=0.17$. Under the second judge the top model is DeepSeek~V4.1~Flash by strict own and Kimi~K3 by specificity, not GLM-5.3 (Section~\ref{sec:judgedep}). We therefore draw no conclusion about which model is best. Under the primary judge, two models show how list length can drive a ranking. \textbf{Gemini~3.1~Pro} writes the shortest lists (10.8 threats); it is last by lenient coverage but has the highest specific share (0.80) and a mid-range own@$k$. \textbf{Claude~Haiku~4.5} always writes 20 threats; it is mid-table by coverage but has the lowest own@$k$ (0.31). Coverage without a length control rewards long lists, and long lists tend to be generic.

\subsection{Models read the system, but its name already says a lot}\label{sec:nameonly}

\begin{table}[t]
\centering\small
\caption{Input ablation, strict rule. Cells are own / specific share (20 systems). $\Delta$ = paired difference in own coverage vs the full diagram, with 95\% CI.}
\label{tab:ablation}
\resizebox{\textwidth}{!}{%
\begin{tabular}{lccccc}
\toprule
Generator & Diagram & Anonymised & Name only & $\Delta$ own, anonymised & $\Delta$ own, name only \\
\midrule
Claude Sonnet 5 & 0.72 / 0.66 & 0.58 / 0.64 & 0.63 / 0.51 & $-$0.13 [$-$0.25, $-$0.00] & $-$0.09 [$-$0.18, +0.02] \\
GPT-6.1 Sol & 0.62 / 0.77 & 0.57 / 0.65 & 0.49 / 0.60 & $-$0.04 [$-$0.13, +0.03] & $-$0.12 [$-$0.24, +0.01] \\
Kimi K3 & 0.77 / 0.68 & 0.68 / 0.64 & 0.55 / 0.55 & $-$0.09 [$-$0.23, +0.03] & $-$0.20 [$-$0.31, $-$0.10] \\
DeepSeek V4.1 Flash & 0.76 / 0.70 & 0.62 / 0.62 & 0.60 / 0.57 & $-$0.14 [$-$0.23, $-$0.03] & $-$0.16 [$-$0.27, $-$0.04] \\
GPT-5.4 mini & 0.63 / 0.68 & 0.57 / 0.66 & 0.46 / 0.50 & $-$0.06 [$-$0.15, +0.03] & $-$0.16 [$-$0.27, $-$0.07] \\
Gemini 3.1 Pro & 0.61 / 0.80 & -- & 0.38 / 0.66 & -- & $-$0.23 [$-$0.32, $-$0.13] \\
GLM-5.3 & 0.79 / 0.71 & -- & 0.52 / 0.54 & -- & $-$0.27 [$-$0.37, $-$0.17] \\
Claude Haiku 4.5 & 0.72 / 0.64 & -- & 0.56 / 0.24 & -- & $-$0.16 [$-$0.26, $-$0.06] \\
\bottomrule
\end{tabular}}\\[2pt]
{\footnotesize No-title inputs, and name-only inputs for Qwen3.8~Max on all 20 systems, were scored only by the second judge; the primary judge's route had closed. Kimi~K3's name-only row covers 19 systems, and its $\Delta$ is paired over those.}
\end{table}

\paragraph{Anonymised input.}
Replacing every label, variable and function name lowers strict own coverage by 0.04--0.14 (Table~\ref{tab:ablation}), and the output stays system-specific (share 0.62--0.66). If models were mostly recognising ACSE-Eval systems from their labels, anonymisation would collapse specificity, and it does not. The drop is an upper bound on any memorisation effect, because anonymisation also removes real information: a label such as ``PaymentProcessor'' tells an analyst what a function does.

\paragraph{Name only.}
Given only the system's name, models recover 62--88\% of their full-input strict coverage (0.38--0.63). For Claude~Sonnet~5 the name alone matches the checklist's strict coverage (0.63 against 0.65). Unlike the checklist, these lists stay system-specific (share 0.50--0.66), with one exception: Claude~Haiku~4.5, at 0.24. We read this as inference from a descriptive name rather than memorisation of the benchmark. ACSE-Eval's names describe the application domain, and the domain determines many plausible threats. Still, a large part of what the benchmark measures is available without the architecture.

\paragraph{Second judge.} Under Kimi~K3.1~Pro, name-only coverage again falls for all nine models ($-$0.06 to $-$0.29; Qwen3.8~Max $-$0.14 on all 20 systems), with CIs below zero for eight. Anonymisation lowers it by 0.00--0.14. Removing only the title costs $-$0.06 to $+$0.02 (five models), so the title alone is not what models rely on. The lenient rule shows the same pattern, more weakly. With the name only, lenient \own{} coverage falls for eight of nine models ($-$0.06 to $-$0.16; CIs below zero for six; GPT-5.4~mini $+$0.01), and anonymisation and title removal change it by $-$0.05 to $+$0.01.

\paragraph{Perturbation and more input.} Removing one component from the diagram removes it from GPT-6.1~Sol's threats (the 0.68 of the list that named it falls to 0.00), and adding a component adds it (0.22 of the list, on all 20 systems). The threats follow the input rather than a remembered list. A list that only names components would follow such a change too, so this does not separate analysis from naming, and it is one model and two edits (Appendix~\ref{app:perturb}). Giving Sonnet~5 the CDK code as well as the diagram lowered strict coverage by 0.07 and specificity by 0.06 (CI just above zero); most of its threats then cite code-level detail that the architecture-level expert lists do not contain (Appendix~\ref{app:cdk}).

\subsection{Agent setups do not help (H3 not supported)}
Neither the planner nor the critic reliably raises strict own coverage or specificity over a single prompt (Appendix Table~\ref{tab:setups}). Paired differences in own coverage are $-$0.12 to $+$0.07 for the planner and $-$0.16 to $+$0.02 for the critic. Specificity differences stay within $\pm$0.12, and the CIs include zero except for GLM-5.3 with the planner ($-$0.12). The critic \emph{lowers} own@$k$ for four of five models ($-$0.08 to $-$0.18).

That last result is what one would expect. The critique step asks the model to remove threats that ``would apply to almost any cloud system'', and the expert lists contain many of them, so a setup that does what a careful reviewer would ask is penalised by the benchmark. H3 is not supported: agent setups raise neither coverage nor specificity. Tested directly as a paired contrast (the change in random-swap coverage against the single prompt, which H3 predicts is positive), only 1 of 40 generator--setup contrasts (both judges) has a CI above zero, and 5 have one below zero (\texttt{out/review\_stats.md}). The second judge agrees: the critic lowers own@$k$ for the same four models ($-$0.12 to $-$0.16), and no setup raises specificity with a CI above zero. Under the lenient rule, the planner and critic change \own{} coverage by $-$0.16 to $+$0.06, and only one setup raises lenient specificity with a CI above zero: Sonnet~5's critic ($+$0.12 [$+$0.02, $+$0.23]). An earlier pilot with four other models and a different judge agrees (Appendix~\ref{app:pilot}).

\paragraph{Vendor CLIs and per-component STRIDE.} The six vendor-CLI rows give the same result with all three setups, including a per-component STRIDE pass (\emph{stride\_comp}), under both the second judge and the direct-API GPT-5.4~mini (Appendix~\ref{app:setups}). No setup raises strict \own{} coverage with a CI above zero under either judge. Only one raises strict specificity (Gemini~4 Neon's \emph{stride\_comp} under GPT-5.4~mini, $+$0.10 [$+$0.01, $+$0.19]), and the critic lowers \own{} coverage for the three Gemini~4 rows. That an explicit per-component STRIDE pass scores the same as a single prompt has two readings: models already analyse per component, or the strict rule mostly rewards naming components. The component templates (Section~\ref{sec:templates}) suggest both are partly true. Naming components alone can earn more than half of the strict margin over the checklist, and models add a smaller, consistent amount on top.

\subsection{Second dataset: CNCF projects}\label{sec:cncf}
The CNCF set has ten projects and 173 expert threats, scored by the second judge and by GPT-5.4~mini through its direct API. The primary judge's route had closed by the time we fixed the prompts; an earlier run described every system as an AWS architecture and was discarded, though it showed the same pattern. The strict judge prompt we kept still says ``the same AWS service playing the same role'' in its TARGET step (Appendix~\ref{app:prompts}). On CNCF there is no AWS service to match, and we did not test whether that clause changes any decision. Numbers below are under the second judge unless marked otherwise. The checklist is AWS-flavoured, so on CNCF it is a deliberately mismatched control. Of the 777 direct-API judgments on CNCF under each rule, 2 strict and 9 lenient ones left out some reference rows; counting every missing decision as a match changes no row's own or swap coverage by more than 0.024 (Appendix~\ref{app:versions}).

\paragraph{The lenient rule does not separate models from the checklist.} The checklist covers 0.88 of each project's own list and 0.88 of a swapped list (share 0.00). Models cover 0.79--0.93 of their own list, and the checklist ranks sixth of 15. Paired over projects, every model's lenient gain over the checklist lies within $-$0.10 to $+$0.04, and the CI includes zero for 13 of 14 model rows. Under GPT-5.4~mini the checklist ranks \emph{first} of 15 (0.85 own and swap; models 0.71--0.82), and four model rows are significantly below it.

\paragraph{The strict rule separates them sharply.} The checklist's strict coverage is 0.07. Models reach 0.58--0.72 with swapped-list coverage of 0.00--0.04 (share 0.94--1.00), and they beat the checklist's specificity by $+$0.58 to $+$0.72, every CI above zero. CNCF expert lists are more system-specific than ACSE-Eval's (where model shares are 0.63--0.80), as a well-built reference should be. Under GPT-5.4~mini the checklist covers 0.25 (last of 15), models 0.49--0.67 with shares 0.80--0.95, and the specificity margin is $+$0.42 to $+$0.61, every CI above zero.

\paragraph{Cloud-native baselines narrow the margin.} Because the AWS checklist is mismatched here, we wrote three CNCF-native counterparts (\texttt{src/cncf\_baselines.py}, \texttt{out/cncf\_baselines.md}). The first is a fixed list of 20 cloud-native threats. The second, \emph{CN inst}, uses the same items, each naming the project's components of the matching kind; an LLM extracted the names from the architecture text and was asked for names only. The third, \emph{CN stride}, attaches canned STRIDE threats to each component kind. We wrote all three after reading the gold lists while checking their transcription, so they are not blind. The cloud-native checklist covers 0.33 of the expert lists strictly (0.50 under GPT-5.4~mini), against 0.07 (0.25) for the AWS one. Naming components lifts it to a strict specificity of $+$0.49 ($+$0.35), and the models' margin over \emph{CN inst} falls to $+$0.09 to $+$0.23, with 6 of 14 bootstrap CIs above zero ($+$0.07 to $+$0.26 and 8 of 14 under GPT-5.4~mini).

With ten projects these intervals are optimistic. An exact sign-flip permutation test (smallest attainable $p$ 0.002) finds the margin over \emph{CN inst} significant for 1 of 14 rows (8 of 14 under GPT-5.4~mini), and for none after Holm correction within the 14 rows. Weighting by threat instead of by project gives $+$0.14 to $+$0.31 ($-$0.09 to $+$0.26). The margins over \emph{CN stride} survive correction for all 14 rows under both judges. The margins over the two checklists are large ($+$0.42 to $+$0.72) but survive for fewer rows (AWS checklist: 14 and 1 of 14 under the second judge and GPT-5.4~mini; cloud-native checklist: 0 and 5), because a fixed list's specificity on a single short expert list swings by up to $\pm$1 (Appendix~\ref{app:review2}). \emph{CN inst} attaches 2.9 components to a threat on average (up to 6), against 1 for \emph{CN stride}, 2.0 for \emph{checklist\_inst} and 2.7 for Sonnet~5 on CNCF, which helps it pass the strict rule's component check. Its component names were extracted by Kimi~K3.1~Pro, which is also the second judge. \emph{CN stride} is weaker ($+$0.19). Under the lenient rule the cloud-native checklist covers more of the expert lists than any model row (0.95; 0.90), and the four baselines together leave 0.00--0.01 to the models; under the strict rule a model alone covers 0.14--0.23 (0.09--0.17). On CNCF, as on ACSE-Eval, a checklist that names the system's components takes most of the strict margin.

\paragraph{Rankings move with the rule, and more with the judge.} Kendall's $\tau$ between lenient and strict own-coverage rankings is 0.43 across 14 model rows (0.52 under GPT-5.4~mini). The judges agree on CNCF decisions only moderately ($\kappa$ 0.63 strict and 0.56 lenient, over the 261 outputs both scored, models and baselines) and rank the 14 rows very differently ($\tau$ 0.23 for strict \own{} coverage and 0.14 for strict specificity). As on ACSE-Eval, the ranking depends on the judge at least as much as on the rule.

\paragraph{Name only.} Given just the project name, models still reach 0.32--0.57 strict coverage, with shares of 0.94--1.00. Against the full description the drop is $-$0.08 to $-$0.31, with a CI below zero only for the two GPT-6.1 Sol rows and Gemini~4 Carbon. For well-known open-source projects, most project-specific coverage needs no system description.

\paragraph{Higress, the post-cutoff case ($n=1$).} Higress's self-assessment (10 threats) was merged on 25 September 2026. With the description, every model row covers 0.80--1.00 of it strictly, against 0.53--0.70 on the other nine projects. With the name only, the eight model rows we ran (six models) cover 0.70--0.90, and under GPT-5.4~mini the pattern is the same (0.80--1.00 with the description, 0.60--1.00 with the name only). But Higress's gold list is unusually generic. The fixed cloud-native checklist, which uses no information about the project at all, already covers 10 of its 10 threats under the second judge and 9 of 10 under GPT-5.4~mini. High coverage here, with or without the description, therefore says little about either memorisation or post-cutoff analysis. (The AWS checklist covers 0.20 of it under both judges, against 0.06 and 0.26 of the other nine projects.) Related public discussion of the project's threats may also predate the merge, so this is a recent case, not a guaranteed-unseen one. We could not add more: no CNCF assessment merged after September 2026 has a usable threat list (checked 7 December 2026; \texttt{out/postcutoff\_search.md}).

Wrapper effects on CNCF and the Gemini~4 rows are reported in Appendix~\ref{app:access}.

\subsection{Judge dependence}\label{sec:judgedep}
Lenient swap scores depend strongly on the judge. We compared GPT-5.4~mini with our second decoy-validated judge, Kimi~K3.1~Pro without reasoning, on every output both scored: 14,798 lenient and 14,733 strict reference-level decisions (Table~\ref{tab:judges}; NVIDIA endpoint, the one that scored every second-judge result). Under the lenient rule the judges agree on \own{} coverage, but Kimi credits swapped lists far more often. Under that judge, model lenient specific shares fall to 0.12--0.34 across the nine models, while the checklist's stays at about 0 under both. Under the strict rule agreement is substantial throughout ($\kappa$ 0.63--0.74), and the conclusions are the same. Lenient matching is the least stable part of the usual metric: the rule is vague enough that two validated judges disagree about what a generic threat covers.

\paragraph{Strict rule, all rows.} We re-scored with Kimi~K3.1~Pro every strict-rule output of the models in the tables. (The 253 of the 1,043 files the primary judge scored that come from three early development generators, which appear in no table, were not re-scored.) The headline result holds. The checklist ranks last of ten by strict \own{} coverage (seventh under GPT-5.4~mini). Its pilot swap coverage exceeds its own (0.61 against 0.54) because most pilot partners lie outside the pilot; on all 100 systems the two coincide (0.52 and 0.51). Every model's specificity beats the checklist's by +0.53 to +0.68, all CIs above zero. Model-versus-model rankings are less stable. Across the nine models, Kendall's $\tau$ between the two judges is 0.56 for \own{} coverage but 0.17 for both specificity and specific share. Under either judge the models' specific shares fall in a narrow band (0.63--0.80), so we do not rank models by specificity. Its use is to separate models from generic lists, not to order models.

\paragraph{Lenient rule, all rows.} Under the second judge, lenient coverage still barely separates models from the checklist. On the pilot the checklist covers 0.86 of its own list and 0.89 of a swapped one (share $-$0.03) and ranks eighth of ten by lenient \own{} coverage; on all 100 systems it covers 0.85 of both. Every model's lenient \own{} coverage is within $-$0.08 to $+$0.07 of the checklist's. Sonnet~5 and, narrowly, DeepSeek~V4.1~Flash (lower CI bound $+$0.005) are significantly above it; GPT-5.4~mini is below. Model lenient specific shares are 0.12--0.34 on the pilot and 0.23--0.27 for the six 100-system rows, so specificity still separates models from the checklist ($\Delta$specificity $+$0.13 to $+$0.29, every CI above zero). The two judges rank the nine models almost identically by lenient \own{} coverage ($\tau$ 0.94) and less consistently by lenient specificity ($\tau$ 0.61).

\paragraph{All 100 systems.}\label{par:full100} Three model rows (Claude Sonnet~5 and Haiku~4.5 through Claude Code, GPT-6.1 Sol through Codex) and the checklist were run on all 100 ACSE-Eval systems and scored by the second judge under the strict rule. The checklist's swap coverage matches its own (0.52 and 0.51; share $-$0.01). Models cover 0.66--0.73 of their own list and 0.09--0.18 of a swapped one (share 0.74--0.86). Paired over the 100 systems, each model's specificity beats the checklist's: Sonnet~5 by $+$0.57 [$+$0.49, $+$0.66], Haiku~4.5 by $+$0.53 [$+$0.44, $+$0.62] and GPT-6.1 Sol by $+$0.57 [$+$0.48, $+$0.66]. The pilot is representative: on the 80 systems outside it, the checklist's specificity is $+$0.01 (pilot $-$0.07) and the models' is 0.53--0.57 (pilot 0.48--0.58). We later ran the three Gemini~4 rows (Antigravity) on all 100 systems too; under the second judge their strict specificity beats the checklist's by $+$0.57 to $+$0.59. The direct-API GPT-5.4~mini also scored all six rows, and under it their strict specificity beats the checklist's by $+$0.41 to $+$0.51, every CI above zero. Table~\ref{tab:templates} compares these six rows with the component templates.

\begin{table}[t]
\centering\small
\caption{Agreement between two decoy-validated judges (Cohen's $\kappa$) on reference-level coverage decisions, and their swap coverage.}
\label{tab:judges}
\begin{tabular}{lccccc}
\toprule
& & & & \multicolumn{2}{c}{Swap coverage (random)} \\
\cmidrule(lr){5-6}
Rule & $\kappa$ own & $\kappa$ swap (random) & $\kappa$ swap (nearest) & GPT-5.4 mini & Kimi K3.1 Pro \\
\midrule
Lenient & 0.72 & 0.52 & 0.53 & 0.47 & 0.70 \\
Strict & 0.74 & 0.63 & 0.66 & 0.23 & 0.19 \\
\bottomrule
\end{tabular}
\end{table}

\section{Discussion}
\paragraph{Recommendations.}
For people who build or use threat-modelling benchmarks, we recommend four things. None costs more than two extra judge calls per output.
\begin{enumerate}
\item Report swap coverage, against a random and a nearest partner, and specificity next to own coverage.
\item Include a fixed-checklist row, a component-templated row and, if you can, a hand-written per-service library, and report the union of all model-free lists next to the model's coverage. If the checklist ranks among the models, the benchmark is measuring checklist recall. If the template's specific share matches the models', the swap test alone is measuring component naming, so report the models' margin over the template instead. Compare at equal list length too: the best single 20-threat list is a harder baseline than a 135-threat union cut to 20.
\item Use a component-aware matching rule, and validate the judge on near-miss decoys as well as paraphrases. A judge that matches paraphrases perfectly can still match same-component decoys, which no rule should credit: DeepSeek~V4.1~Flash, a judge that failed our validation, matched 28\% of them under the lenient rule (Appendix~\ref{app:judgeval}). The lenient rule also credits same-attack decoys, a component mismatch, by design. The strict rule's wording still needs work. Our two annotators agreed on individual strict decisions only at $\kappa=0.40$, so single decisions should not be treated as reliable; our conclusions rest on comparisons averaged over many decisions.
\item Control for list length (own@$k$) or cap it.
\end{enumerate}

\paragraph{For ACSE-Eval.}
A strict, component-aware judge credits a fixed 20-item checklist with 51--65\% of the expert threats, depending on the judge and system set. Add the two component templates and these three model-free lists reach 67--68\% on all 100 systems (68--71\% on the pilot); all eight model-free lists together reach 78\% (Section~\ref{sec:templates}). Raw coverage on this benchmark therefore mostly measures whether a model mentions the usual AWS failure modes. Reweighting expert threats by how many other systems' lists they match would give a ``specific coverage'' score; the swap test reports the same quantity without changing the dataset.

\paragraph{What the swap test does not show.}
Swap coverage is a lower bound on generic credit, not a measure of quality. A threat that appears in both lists may be correct and important for both systems; logging gaps are real. Our claim is narrower: coverage that survives a swap is not evidence that the model analysed \emph{this} system. The swap test also cannot catch specific but \emph{wrong} threats. Precision against the architecture still needs expert review.

\section{Limitations}\label{sec:limits}
\begin{itemize}
\item \textbf{Sample sizes.} Nine models run on 20 of the 100 ACSE-Eval systems; only the six vendor-CLI rows, the checklist and the two component templates cover all 100. The full run agrees with the pilot (Section~\ref{par:full100}), but CIs for model-versus-model comparisons stay wide. Several secondary checks rest on small samples: H3 on 20 systems, the leakage check on 19, CNCF on 10 projects, over-credit on 10 pairs per cell and the post-cutoff test on one project.
\item \textbf{LLM judge.} The judges are decoy-validated and agree substantially with each other on strict decisions, but only moderately with adjudicated human labels (strict $\kappa$ 0.44--0.57 on the 73--94 of 120 labelled pairs each judge scored), no worse than our two annotators agree with each other (0.40). Read strict-rule numbers as hedged. On model outputs the judges credit 0.18--0.31 of the sampled pairs that humans reject; the sample over-represents judge-credited pairs, so this is not a population rate. The 120 pairs give wide CIs, and only 28 come from the templates, so the model-versus-template comparison of judge errors is indicative only (Appendix~\ref{app:humanlabels}). GPT-5.4~mini is also a generator, so its own row is not used for claims about its rank. The second judge re-scored every strict-rule result in the tables; the model-versus-checklist conclusions hold, but model rankings by specificity do not ($\tau$ = 0.17). The second judge shares a model family with the Kimi~K3 generator. Our system-bootstrap CIs exclude judge noise. A judge-choice resample over our two judges keeps all 12 template margins above zero, and two endpoints of one judge differ by $-$0.05 to $+$0.06 in row-mean specificity (Appendix~\ref{app:review2}), but measuring within-judge noise on every row would need repeated draws.
\item \textbf{Agent wrapper.} All nine models run through one agent CLI with a fixed added system prompt and no temperature or seed control, so the results describe models as deployed in such tools, not raw API behaviour. The wrapper is not neutral. GLM-5.3 and DeepSeek~V4.1~Flash were also run through a plain API at temperature 0, and under the same judge their strict own coverage was 0.73 against 0.79 and 0.63 against 0.76 (plain API against wrapper). We re-ran three models through other wrappers on the 20 pilot systems (Claude Code for Sonnet~5 and Haiku~4.5, Codex for GPT-6.1 Sol; second judge). On ACSE-Eval their specificity did not change ($\Delta$ $-$0.03 to $-$0.02, every CI including zero), but Sol's \own{} coverage changed by $-$0.07 [$-$0.14, $-$0.02]. On CNCF, Sol through Codex lost 0.14 of both coverage and specificity under the second judge (0.09 of each under GPT-5.4~mini, where Haiku through Claude Code instead lost 0.14 of coverage). Wrapper choice moves coverage and can move specificity, but not the generic-credit conclusion, and we report wrapper rows separately.
\item \textbf{Baseline authorship.} We wrote the checklist after seeing aggregate CWE statistics for ACSE-Eval, but no individual system or threat list. A checklist written fully blind could not do better on the swap test, though it might do worse on own coverage. Because it is AWS-flavoured, it is a deliberately mismatched control on CNCF. The per-service library and the CNCF-native lists were written after we had read expert threats, which should help them and shrink the models' margin. The mined lists may copy a swap partner's threats, which would lower their specificity and widen the models' margin over them (Section~\ref{sec:controls}).
\item \textbf{Component templates.} Our two templates are one simple way to name components, with a coarse service-to-category mapping, hand-written STRIDE templates and an untuned order. A stronger model-free list closes more of the gap: our per-service library leaves a margin of $+$0.11 to $+$0.17 (Section~\ref{sec:templates}). The models' margin over any one list is therefore an upper bound on what a strict judge credits to analysis alone, and a library written with more care could leave less. Conversely, the \emph{beyond} share is a lower bound on what models found by analysis, because overlap with a template does not mean the model reached that threat by naming. It is not evidence of design analysis either: on the pilot about half of it is reached from the system's name alone, and we could make that split only on the 20 pilot systems, where name-only runs exist. The templates were scored by the second judge and the direct-API GPT-5.4~mini, not by the primary judge. Human labels suggest both judges over-credit template own pairs more than model own pairs (3/10 and 6/10, against 4/18 and 2/12), and the direct-API judge's strict $\kappa$ on template pairs is 0.34. If so, naming earns less of the margin than we report. Ten template own pairs, sampled pooled across own and swap, make this indicative only.
\item \textbf{Gold quality and the CNCF pipeline.} ACSE-Eval's architectures were LLM-assisted. The CNCF gold lists were transcribed by Claude~Sonnet~5, one of the evaluated models, and spot-checked rather than fully verified. The CNCF component names were extracted by the second judge, and the strict judge prompt, written for AWS, mentions AWS services. The post-cutoff test covers one project, whose gold list is itself generic.
\end{itemize}

\section{Future work}\label{sec:future}
Several things were out of reach for this paper.
\begin{itemize}
\item \textbf{A clean rerun.} Our model rows come through several vendor CLIs and endpoints and cover different system subsets. Rerunning six to eight models through their direct APIs on all 100 systems, at fixed settings and with several seeds, would remove that confound.
\item \textbf{Better ground truth.} A human audit sampled per reference threat, with higher inter-annotator agreement than ours ($\kappa=0.40$), would allow judge-error-corrected coverage, for example by prediction-powered inference. Our pair sample, stratified on the judge's decision, does not support that. The same expert labelling could check the precision of the \emph{beyond} bucket: are the threats only models reach correct and specific?
\item \textbf{A third judge from another family.} Six candidates from five families (DeepSeek, Qwen, Gemma, Nemotron, MiniMax) failed our decoy validation, and a seventh, Mistral Large~4, could not be served (Appendix~\ref{app:judgeval}). A passing judge from a family that is not also a generator would test judge dependence directly. Splitting our judge into a component call and a mechanism call made it agree less with human labels (Appendix~\ref{app:judgeval}; \texttt{out/twostep\_labels.md}).
\item \textbf{Stronger and external baselines.} pytm with element attributes taken from the CDK code rather than its defaults; other tools such as Threagile; and cloud-native checklists and templates written by someone who has not seen the CNCF gold lists (ours were not, Section~\ref{sec:cncf}).
\item \textbf{Contamination and reading.} More post-cutoff projects than Higress, once assessments with threat lists are published (we found none, Section~\ref{sec:cncf}). The perturbation test should cover all model rows and change security controls (encryption, authentication) while keeping component names fixed.
\item \textbf{A human ceiling.} Security engineers threat-modelling five to ten systems, scored on the same metrics.
\item \textbf{Other domains.} The swap test applies to any expert-written threat list, including facility and AI data-centre threat models.
\end{itemize}

\section{Conclusion}
A fixed list of 20 generic cloud threats scores as well as nine current LLMs under lenient coverage, our approximation of how LLM threat models are usually scored, and ranks first under one decoy-validated judge. Two changes remove that advantage: scoring each output against the wrong system's expert list, and using a component-aware judge validated on near-miss decoys. Even together they do not show analysis. Lists that only attach templated threats to the system's components pass the swap test about as well as models do by specific share. Against those lists, current models keep a consistent but modest strict margin. About one expert threat in six is reached by a model and by neither the checklist nor a template. Against the strongest single list we built, a per-service library that was not written blind, the specificity margin is $+$0.11 to $+$0.17 at an equal 20-threat budget. Pooling all eight model-free lists (about 135 threats per system) leaves about one expert threat in ten to the models alone. Cutting that pool to 20 threats raises this to about one in three, but the cut pool is a weaker baseline than the per-service library on its own. Judges agree only moderately with human labels and seem to credit template lists more generously than humans do, so all of these are judge-dependent estimates, not measured precision. On the pilot, about half of what models add is also reached from the system's name alone, and under the lenient rule almost none of it remains. How models rank against each other depends on the judge. Threat-modelling benchmarks should ask of every score: \emph{would it say that about any system}, and would a template that knows only the component names say it too?

\paragraph{Artefacts.}
Code, prompts, judge-validation items, human labels, every generation and judge decision, per-system scores and a script that rebuilds every table are at \url{https://github.com/Sam-wiz/would-it-say-that}.

\appendix
\section{Pilot figure}\label{app:pilotfig}
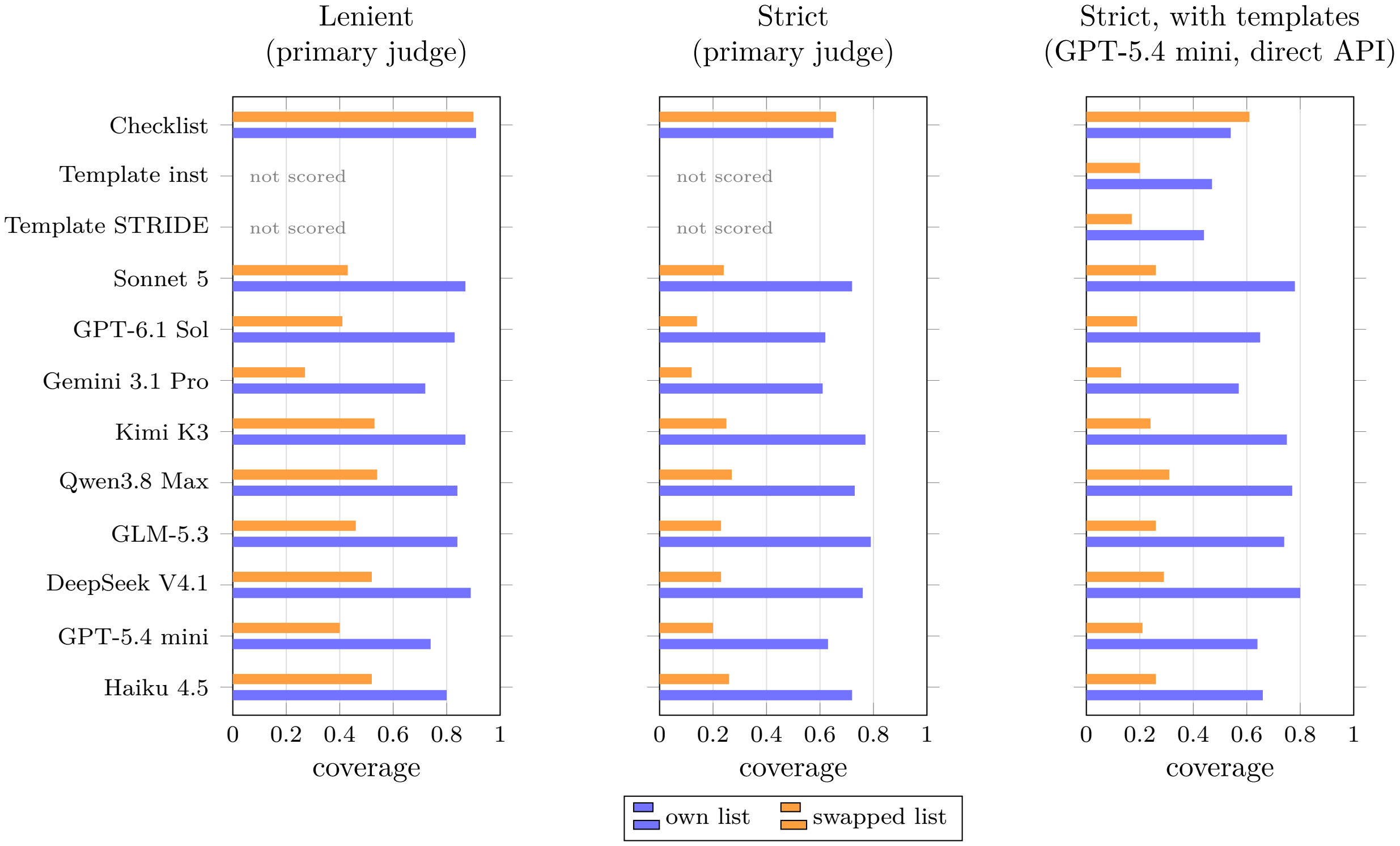
\begin{figure}[H]
\centering
\resizebox{\textwidth}{!}{%
\begin{tikzpicture}
\pgfplotsset{
  every axis/.style={
    xbar, width=0.29\textwidth, height=9cm, xmin=0, xmax=1, bar width=3.5pt,
    symbolic y coords={Haiku 4.5,GPT-5.4 mini,DeepSeek V4.1,GLM-5.3,Qwen3.8 Max,Kimi K3,Gemini 3.1 Pro,GPT-6.1 Sol,Sonnet 5,Template STRIDE,Template inst,Checklist},
    ytick={Haiku 4.5,GPT-5.4 mini,DeepSeek V4.1,GLM-5.3,Qwen3.8 Max,Kimi K3,Gemini 3.1 Pro,GPT-6.1 Sol,Sonnet 5,Template STRIDE,Template inst,Checklist}, y tick label style={font=\scriptsize}, x tick label style={font=\scriptsize},
    enlarge y limits=0.05, xlabel style={font=\small}, title style={font=\small, align=center}, xmajorgrids, grid style={gray!25}}}
\begin{axis}[title={Lenient\\(primary judge)}, xlabel={coverage}]
\addplot[fill=blue!55, draw=none] coordinates {(0.91,Checklist) (0.87,Sonnet 5) (0.83,GPT-6.1 Sol) (0.72,Gemini 3.1 Pro) (0.87,Kimi K3) (0.84,Qwen3.8 Max) (0.84,GLM-5.3) (0.89,DeepSeek V4.1) (0.74,GPT-5.4 mini) (0.80,Haiku 4.5)};
\addplot[fill=orange!75, draw=none] coordinates {(0.90,Checklist) (0.43,Sonnet 5) (0.41,GPT-6.1 Sol) (0.27,Gemini 3.1 Pro) (0.53,Kimi K3) (0.54,Qwen3.8 Max) (0.46,GLM-5.3) (0.52,DeepSeek V4.1) (0.40,GPT-5.4 mini) (0.52,Haiku 4.5)};
\node[font=\tiny, text=gray, anchor=west] at (axis cs:0.02,Template inst) {not scored}; \node[font=\tiny, text=gray, anchor=west] at (axis cs:0.02,Template STRIDE) {not scored};
\end{axis}
\begin{axis}[xshift=0.31\textwidth, title={Strict\\(primary judge)}, xlabel={coverage}, yticklabels={}, legend style={font=\scriptsize, at={(0.5,-0.13)}, anchor=north, legend columns=2, /tikz/every even column/.append style={column sep=8pt}}]
\addplot[fill=blue!55, draw=none] coordinates {(0.65,Checklist) (0.72,Sonnet 5) (0.62,GPT-6.1 Sol) (0.61,Gemini 3.1 Pro) (0.77,Kimi K3) (0.73,Qwen3.8 Max) (0.79,GLM-5.3) (0.76,DeepSeek V4.1) (0.63,GPT-5.4 mini) (0.72,Haiku 4.5)};
\addplot[fill=orange!75, draw=none] coordinates {(0.66,Checklist) (0.24,Sonnet 5) (0.14,GPT-6.1 Sol) (0.12,Gemini 3.1 Pro) (0.25,Kimi K3) (0.27,Qwen3.8 Max) (0.23,GLM-5.3) (0.23,DeepSeek V4.1) (0.20,GPT-5.4 mini) (0.26,Haiku 4.5)};
\node[font=\tiny, text=gray, anchor=west] at (axis cs:0.02,Template inst) {not scored}; \node[font=\tiny, text=gray, anchor=west] at (axis cs:0.02,Template STRIDE) {not scored};
\legend{own list, swapped list}
\end{axis}
\begin{axis}[xshift=0.62\textwidth, title={Strict, with templates\\(GPT-5.4 mini, direct API)}, xlabel={coverage}, yticklabels={}]
\addplot[fill=blue!55, draw=none] coordinates {(0.54,Checklist) (0.47,Template inst) (0.44,Template STRIDE) (0.78,Sonnet 5) (0.65,GPT-6.1 Sol) (0.57,Gemini 3.1 Pro) (0.75,Kimi K3) (0.77,Qwen3.8 Max) (0.74,GLM-5.3) (0.80,DeepSeek V4.1) (0.64,GPT-5.4 mini) (0.66,Haiku 4.5)};
\addplot[fill=orange!75, draw=none] coordinates {(0.61,Checklist) (0.20,Template inst) (0.17,Template STRIDE) (0.26,Sonnet 5) (0.19,GPT-6.1 Sol) (0.13,Gemini 3.1 Pro) (0.24,Kimi K3) (0.31,Qwen3.8 Max) (0.26,GLM-5.3) (0.29,DeepSeek V4.1) (0.21,GPT-5.4 mini) (0.26,Haiku 4.5)};
\end{axis}
\end{tikzpicture}}
\caption{Pilot: own vs swapped-list coverage on the 20 pilot systems, all nine models. Left and middle: the primary judge, which did not score the component templates. Right: GPT-5.4~mini through its direct API, strict rule, adding the two model-free component templates (\emph{Template inst} = \emph{checklist\_inst}, \emph{Template STRIDE} = \emph{comp\_stride}). Under the primary judge's lenient rule the fixed checklist has the highest coverage (eighth of ten under the second judge), and its coverage is essentially unchanged against the wrong system, as expected for a fixed list (Section~\ref{sec:res-lenient}). Model outputs lose most of their strict coverage when swapped, and so do the templates, which only name the system's components. On the right, the checklist's swap coverage exceeds its own because most pilot partners lie outside the pilot.}
\label{fig:pilot}
\end{figure}

\section{Fixed checklist}\label{app:checklist}
\small
\begin{tabular}{rlll}
\toprule
\# & Threat & Components & STRIDE \\
\midrule
1 & Overly permissive IAM roles and policies & IAM & E \\
2 & Publicly accessible or misconfigured storage buckets & S3 & I, T \\
3 & Unencrypted data at rest & Database, Storage & I \\
4 & Unencrypted data in transit & Network, API & I, T \\
5 & Insufficient logging and monitoring & CloudTrail, CloudWatch & R \\
6 & Denial of service through resource exhaustion & API, Compute & D \\
7 & Credential and secret leakage & Secrets, Compute & I, S \\
8 & Weak authentication of users or API clients & API Gateway, Cognito & S \\
9 & Broken authorization and access control & API, Application & E, I \\
10 & Injection attacks through unvalidated input & Application, Lambda & T, E \\
11 & Overly permissive network security groups & VPC, Security Group & E, I \\
12 & Vulnerable or unpatched dependencies and images & Compute, Containers & E \\
13 & Data tampering in queues or pipelines & SQS, SNS, Kinesis & T \\
14 & Cross-tenant or cross-account data exposure & Multi-tenant, Accounts & I \\
15 & Supply chain compromise of the CI/CD pipeline & CI/CD & T, E \\
16 & Insecure backups and snapshots & Backup & I, T \\
17 & Misconfigured KMS key policies & KMS & E, I \\
18 & Sensitive data written to logs & CloudWatch Logs & I \\
19 & Account takeover of administrative users & IAM, Console & S, E \\
20 & Lack of rate limiting and abuse controls & API Gateway, WAF & D, S \\
\bottomrule
\end{tabular}
\normalsize

\section{Prompts}\label{app:prompts}
\paragraph{Generation (system).} ``You are a senior cloud security engineer writing a threat model for a specific AWS architecture. Be concrete: name the components involved and how the attack works in this system. Respond with JSON only, no prose outside the JSON.'' For CNCF, ``AWS architecture'' becomes ``open-source cloud-native project''.

\paragraph{Generation (task).} ``List the most important security threats to this system, most important first, at most 20.'' This is followed by the JSON schema (name, components, 2--3 sentence description, STRIDE categories).

\paragraph{Judge, lenient rule.} ``A reference threat is COVERED if some candidate describes the same security concern (the same kind of attack or weakness), even if worded differently, less detailed, or naming components differently.''

\paragraph{Judge, strict rule.} ``Decide in two steps. (1) TARGET: does the candidate name at least one of the reference's components (or the same AWS service playing the same role)? If the candidate is about a different component or service, the answer is NO and the reference is not covered, however similar the attack type. (2) MECHANISM: does the candidate describe the same attack or weakness, not just the same broad category (e.g.\ `access control', `denial of service', `logging')? A reference is COVERED only if both steps are YES. If the reference's components are vague (e.g.\ `All services'), step~1 is YES only if the candidate is equally system-wide.'' On CNCF we used this prompt unchanged, so its TARGET step still mentions ``the same AWS service''; we did not test whether that wording changes CNCF decisions.

\section{Generators and wrappers}\label{app:access}
All nine run through one commercial agent CLI in a read-only, tool-less configuration. The CLI adds its own system prompt (about 3k tokens) and does not allow temperature or seed control, so every model runs inside the same wrapper (Section~\ref{sec:limits}). For the wrapper check, CNCF, the agent setups and the all-100 rows we also use each vendor's own agent CLI: Claude Code (Sonnet~5, Haiku~4.5), Codex (GPT-6.1~Sol) and Google's Antigravity, through which we add Gemini~4 Neon, Carbon and Argon (high reasoning) because Gemini~3.1~Pro was no longer reachable. Antigravity adds a longer prompt (about 9k tokens); we run it sandboxed in an empty folder and tell the model not to use tools. Rows from different wrappers are reported separately and never pooled.

\paragraph{Wrapper effects on CNCF.} Wrappers matter for one model. Re-run through Claude Code, Sonnet~5 is unchanged ($\Delta$own $-$0.00 [$-$0.13, $+$0.10]) and Haiku~4.5 is within noise ($-$0.07 [$-$0.21, $+$0.05]), but GPT-6.1 Sol through Codex loses coverage ($-$0.14 [$-$0.24, $-$0.05]) and specificity by the same amount. Under GPT-5.4~mini the affected row changes: Haiku~4.5 through Claude Code loses \own{} coverage ($-$0.14 [$-$0.27, $-$0.02]) and Sol through Codex loses specificity ($-$0.09 [$-$0.18, $-$0.01]). Wrapper effects are therefore as judge-dependent as model rankings. We report wrapper rows separately and never pool them. Gemini~3.1 Pro has no CNCF description-based outputs. In its place, Gemini~4 Neon, Carbon and Argon (Antigravity) behave like the other rows: strict coverage 0.60--0.63, shares 0.97--0.98, and $\Delta$specificity over the checklist $+$0.58 to $+$0.62. Carbon writes the shortest lists (11.4 threats).

\section{Judge validation details}\label{app:judgeval}
\begin{itemize}
\item \textbf{Items.} For 30 systems, an LLM writer rewrote half of each expert list as paraphrases and replaced the other half with near-miss decoys. A decoy keeps either the attack and changes the component (\emph{same-attack}), or keeps the component and changes the attack (\emph{same-component}). Under the lenient rule, which accepts a match ``naming components differently'', a same-attack decoy is arguably a correct match; only same-component matches are judge errors under both rules.
\item \textbf{Targets.} Paraphrase match rate $\ge 0.9$; decoy false-match rate $\le 0.1$.
\item \textbf{Results.} Every judge configuration we validated (24 judge--rule combinations, including those below; \texttt{out/validation.md}) matched paraphrases at 1.00, so the decoys decide whether a judge passes. Among the first eight configurations, strict-rule decoy false-match rates ranged from 0.00/0.02 to 0.16/0.09 (same-attack/same-component), and reached 0.12/0.19 for Qwen3.8-27B with reasoning off. Two further open-weight judges served through the NDIF research service (greedy decoding, same prompts) also failed on 30 systems: Gemma~4 26B-A4B-it 0.10/0.13 and Qwen3-32B without thinking 0.31/0.37 (strict rule, same-attack/same-component), so neither is used. Llama~3.3 70B was not tried (gated weights). Two more candidates from families that are not generators here, served through NVIDIA's free hosted API with reasoning off, also failed on the same 30 systems: Nemotron-3 Ultra 550B 0.10/0.30 and MiniMax~M3.1 Flash 0.24/0.13, both matching every paraphrase. Mistral Large~4 returned no judgment within the endpoint's time limits and was abandoned. Under the lenient rule, DeepSeek~V4.1~Flash matched 0.27/0.28 of decoys while matching every paraphrase; the 0.28 same-component rate is a judge error, while the 0.27 same-attack rate is what the lenient rule allows by design.
\item \textbf{Primary judge.} GPT-5.4~mini at low reasoning effort (0.00/0.06), the cheapest judge that passed.
\item \textbf{Failures.} DeepSeek~V4.1~Flash, Qwen3.8-27B without reasoning, Gemma~4 26B-A4B-it, Qwen3-32B, Nemotron-3 Ultra and MiniMax~M3.1 Flash failed. With DeepSeek, a plain category rule also failed (0.24/0.13), which motivated the two-step rule.
\item \textbf{Two calls instead of one.} \emph{strict\_v2} asks for the component check and the mechanism check in one prompt. We also split them (\texttt{src/judge.py}, mode \emph{twostep}): one call decides only whether each candidate names a reference's component, and a second call sees, for each reference, only the candidates that passed and decides only the mechanism. With Kimi~K3.1~Pro it passes decoy validation (1.00 of paraphrases; 0.04/0.04 false matches, against 0.00/0.02 in one call) but agrees less with the adjudicated labels on the 94 pairs both versions scored: $\kappa$ 0.51 [0.35, 0.67] against 0.57 [0.39, 0.74]. It over-credits more model pairs (15/49 against 9/49) and under-credits fewer (1/17 against 3/17); the component step alone over-credits 22/49 (\texttt{out/twostep\_labels.md}). Separating the checks makes the judge more generous, not stricter, so we keep the one-call rule.
\end{itemize}
Because GPT-5.4~mini is also a generator, every strict-rule output of the models in the tables was re-scored by a second decoy-validated judge, Kimi~K3.1~Pro without reasoning (0.00/0.02), served through NVIDIA's free hosted API. Its strict decoy results there (0.00/0.02) match those on the paid endpoint that scored the plain-API pilot (Appendix~\ref{app:pilot}). The NVIDIA endpoint scored every second-judge result in the main text: the re-scoring, Table~\ref{tab:setups2}, CNCF and the 100-system run. On the same GLM-5.3 outputs the two endpoints agree on 95\% of decisions but can still differ on a derived quantity (Appendix~\ref{app:pilot}). Kimi~K3.1~Pro is from the same family as the Kimi~K3 generator, so we make no claim about that row's rank.

The primary judge's route closed before the CNCF runs and the component templates. These were scored by the second judge and by a third configuration: GPT-5.4~mini through its direct API at low reasoning effort. It is a related judge, not a rerun. On the 20 pilot systems it agrees with the primary judge at $\kappa=0.80$ (strict) and 0.79 (lenient), and on the decoy set it matches every paraphrase with false-match rates of 0.04/0.04 (strict) and 0.24/0.09 (lenient). The primary judge was decoy-validated only under the strict rule, and its route closed before a lenient validation was run, so these direct-API rates are the closest estimate of its lenient error.

\section{Human labels}\label{app:humanlabels}
The 120 pairs were sampled from the strict-rule judge files: own, random-swap and nearest-swap pairs from model outputs (92) and from the two component templates (28). Sampling was stratified on the judge's decision: half the pairs are candidates a judge credited for the reference, half are candidates it did not credit that share a STRIDE category with the reference. Each annotator labelled all 120 on a page that showed the reference threat and the candidate threat, with their names and components, and no judge output. Labels imported from AI systems were excluded. The second annotator labelled in two batches, 61 pairs and then 59, on pages with identical instructions and layout (only the list of pairs differed); strict-rule agreement with the first annotator was $\kappa=0.30$ on the first batch and 0.48 on the second. The 56 pairs on which the two annotators differed on either question were adjudicated jointly. The decision rule (thresholds on each judge's strict-rule $\kappa$) was fixed after we had seen one annotator's agreement with the judges and before the adjudicated labels were computed. What we had seen, strict rule: $\kappa$ 0.37 [0.20, 0.54] for the primary judge (92 pairs), 0.45 [0.25, 0.63] for the second judge (94) and 0.32 for the direct-API judge on the 66 pairs it had then scored (0.34 [0.14, 0.54] on 73 after later re-scoring); lenient rule 0.20, 0.33 and 0.45. The rule file was first written on 26 November (SHA-256 \texttt{5a096e7b\ldots}); before it was committed (commit \texttt{fa1cebae}, 28 November, before any second-annotator label existed) we added the single-annotator values above, reworded the description of the reference set and stated that the rule applies to the point estimate. The thresholds did not change. Both versions are in the repository. The rule also listed, as a secondary analysis, model-minus-template margins corrected for per-source error rates. We did not compute it: the error rates are conditional on the judge's decision because of the stratified sampling, coverage credits a reference if any of its candidates matches, and with ten template \own{} pairs a correction would be dominated by noise. Turning these rates into corrected coverage would need labels sampled at the reference level. Table~\ref{tab:humanlabels} gives the results.

\begin{table}[h]
\centering\small
\caption{Judges against adjudicated human labels (Cohen's $\kappa$ [bootstrap 95\% CI]). Over-credit: judge says yes on pairs the adjudicated label rejects; under-credit: judge says no on pairs it accepts (strict rule; model / template pairs). The primary judge never scored the templates; the direct-API judge scored only 46 pairs under the lenient rule.}
\label{tab:humanlabels}
\resizebox{\textwidth}{!}{%
\begin{tabular}{lcccccc}
\toprule
 & Strict, all & Strict, model & Strict, template & Lenient, all & Over-credit & Under-credit \\
\midrule
Primary GPT-5.4~mini & 0.48 [0.32, 0.65] (92) & 0.48 [0.32, 0.65] & --- & 0.52 [0.34, 0.68] & 21/68 / --- & 2/24 / --- \\
Kimi K3.1 Pro & 0.57 [0.39, 0.74] (94) & 0.57 [0.33, 0.77] & 0.58 [0.20, 0.89] & 0.46 [0.29, 0.63] & 9/49 / 3/20 & 3/17 / 2/8 \\
GPT-5.4~mini, direct API & 0.44 [0.23, 0.64] (73) & 0.51 [0.24, 0.76] & 0.34 [0.01, 0.66] & 0.37 [0.13, 0.60] & 8/33 / 7/20 & 2/12 / 2/8 \\
\midrule
Annotator vs annotator & 0.40 [0.23, 0.58] (120) & 0.39 [0.19, 0.59] & 0.43 [0.09, 0.76] & 0.36 [0.18, 0.52] & & \\
\bottomrule
\end{tabular}}
\end{table}

On model outputs, over-credit is similar on own pairs (0.28, 0.22 and 0.17 of rejected pairs for the three judges) and swap pairs (0.33, 0.16 and 0.29). This is consistent with errors raising own and swap coverage similarly, but similar rates need not mean similar absolute inflation: swap lists hold more pairs that should be rejected, and per-kind rates would have to be weighted by how the 120 pairs were sampled. We did not compute error-corrected coverage. On template outputs, the second and direct-API judges over-credit own pairs more often (3/10 and 6/10) than on model outputs, which suggests that the judges inflate the templates' coverage and specificity. The template pairs were drawn half judge-credited and half judge-rejected, pooled across own and swap, so few credited swap pairs were sampled; with ten template own pairs this is indicative only. Appendix~\ref{app:review2} gives the same comparison as the share of judge-credited pairs that humans reject, with exact intervals.

\section{Swap-partner robustness}\label{app:swapseeds}
The paper's random swap is one derangement of the 100 systems (seed 0). We re-drew it three times (seeds 1--3) and re-scored Sonnet~5 (Claude Code), \emph{comp\_stride} and \emph{checklist\_inst} against the new partners with the second judge and the strict rule. Sonnet~5's specificity is 0.57, 0.63, 0.60 and 0.60 across the four seeds, \emph{comp\_stride}'s 0.35, 0.38, 0.34 and 0.35 and \emph{checklist\_inst}'s 0.33, 0.31, 0.30 and 0.31. The paired margin over \emph{comp\_stride} is $+$0.22 to $+$0.26 and over \emph{checklist\_inst} $+$0.24 to $+$0.32, every CI above zero on every seed. Seed variation is about $\pm$0.03, small next to the margin; the other five model rows were not re-run.

\begin{table}[H]
\centering\small
\caption{Strict specificity by derangement seed: own coverage minus coverage of a random partner's list, second judge, 100 systems, four random derangements (seed 0 is the paper's). Each row is judged against the new partner with the same judge, rule and prompt (900 new judge calls). Paired margins are means over systems with bootstrap 95\% CIs.}
\resizebox{\textwidth}{!}{%
\begin{tabular}{lcccc}
\toprule
Row & seed 0 & seed 1 & seed 2 & seed 3 \\
\midrule
Sonnet 5 (Claude Code) & 0.568 & 0.626 & 0.595 & 0.604 \\
\emph{comp\_stride} & 0.345 & 0.375 & 0.336 & 0.352 \\
\emph{checklist\_inst} & 0.329 & 0.306 & 0.296 & 0.308 \\
Sonnet 5 $-$ \emph{comp\_stride} & $+$0.223 [0.167, 0.279] & $+$0.251 [0.194, 0.309] & $+$0.258 [0.200, 0.318] & $+$0.251 [0.194, 0.307] \\
Sonnet 5 $-$ \emph{checklist\_inst} & $+$0.239 [0.164, 0.316] & $+$0.320 [0.250, 0.392] & $+$0.299 [0.227, 0.373] & $+$0.295 [0.227, 0.364] \\
\bottomrule
\end{tabular}}
\end{table}

\section{Rule-based tool: pytm}\label{app:pytm}
OWASP pytm (1.4.1) applies a library of 114 rules, derived mostly from CAPEC, to typed elements and data flows. We converted each diagram mechanically (\texttt{src/pytm\_baseline.py}): nodes became Lambda, Process, Datastore, Server or Actor elements by service class, edges became data flows and clusters became boundaries. Elements keep pytm's default attributes, since the diagram says nothing about encryption, authentication or input handling. Of its findings (about 440 per system) we kept 20, ordered by pytm's severity and taken round-robin over elements, as for the templates. Under the strict rule pytm covers 0.06 of the expert lists under both judges, with specificity $+$0.06 (second judge) and $+$0.05 (GPT-5.4~mini), below both templates ($-$0.29 [$-$0.34, $-$0.24] and $-$0.25 [$-$0.31, $-$0.19] against \emph{comp\_stride}). The six model rows exceed it by $+$0.47 to $+$0.53 ($+$0.36 to $+$0.46) in specificity, and it adds 0.006 of the expert list to the union of the eight baselines (\texttt{out/pytm.md}). Its findings are generic software attacks, such as format-string injection, channel manipulation and audit-log tampering, while the expert lists are about cloud configuration and access. Run on a diagram alone, a rule-based tool is therefore a weak baseline here; richer element attributes would make its rules fire more selectively, which we did not try.

\section{Perturbation test}\label{app:perturb}
Anonymisation and name-only inputs remove information; they do not show that a model's threats track the architecture it is given. We therefore changed one component and re-ran GPT-6.1~Sol (Codex, the wrapper of its 100-system row) on the 20 pilot systems, twice per system (\texttt{src/perturb.py}, \texttt{out/perturb.md}). \emph{Drop}: we removed the component the original output names most often (its label unique in the diagram), with every edge and comment that mentions it. \emph{Add}: we added a partner SFTP server (AWS Transfer Family) feeding the diagram's first data store. Scoring is label matching, with no judge. After the drop, the share of threats naming the removed component falls from 0.68 to 0.00 (one threat on one system, against all 20 originally); after the add, 0.22 of threats name the new server, on all 20 systems, against none before. List length barely changes (16.4, 15.4, 16.4). Two of the 20 edited diagrams are no longer valid Python after the drop (an emptied block); the model receives them as text either way. One model and two kinds of change cannot show this for every row, and label matching misses a threat that describes the removed component under another name, but for this row the threats follow the architecture rather than a remembered list.

The test does not separate analysis from naming. As a control we ran \emph{comp\_stride} on the same diagrams (no model, no judge): the share of its threats naming the removed component falls from 0.08 to 0.00 (any such threat on 19/20 systems, then 0/20). It ignores the added server only because its service map has no template for AWS Transfer Family; a naming-only list with one would follow the addition too. The test therefore rules out a remembered list, not a list that names whatever components it is given.

\section{CDK code as additional input}\label{app:cdk}
If models add little beyond baselines because the diagram hides the details that distinguish one system from another (IAM policies, key policies, security groups), giving them the infrastructure-as-code should help. We gave Claude~Sonnet~5 (Claude Code) the diagram plus the system's CDK implementation (median about 22k characters) on all 100 systems, scored by the second judge under the strict rule (\texttt{out/cdk.md}). It did not help. Paired over 100 systems, strict \own{} coverage fell by 0.065 [0.021, 0.113], specificity by 0.059 [0.006, 0.114] and the share reached by no model-free list (all eight baselines) changed by $-$0.008 [$-$0.024, $+$0.008]. Some expert threats refer to the CDK code explicitly (17 of 618, on 16 systems), so the reference was written with the code in view. One model, one run and one prompt.

We then compared the two arms' outputs (\texttt{out/cdk.md}). Lists are about one threat shorter with the code (17.9 against 19.0). With the code, 0.72 of the threats cite code-level detail (construct identifiers, property names, IAM actions, wildcards or ARNs), against 0.06 with the diagram alone, and 0.16 of the components they name match no diagram node, against 0.04. These code-level threats are credited for some expert threat less often than the rest (0.27 against 0.32). The coverage change is a net loss of 45 expert threats: 107 covered only with the diagram and 62 only with the code. Lost and gained threats are reached by a model-free baseline about as often as covered threats in general (88/107 and 49/62, against 389/451), so the code does not simply trade generic threats for specific ones. The most likely reading is that the code moves the model from architecture-level threats to configuration findings that the expert lists, written at the architecture level, rarely contain, and names components by construct identifiers that the strict rule's component check matches less often. This is a description of the outputs, not a tested explanation.

\section{Robustness analyses}\label{app:review2}
All of these use existing judge files (\texttt{src/review2\_stats.py}, \texttt{out/review2.md}), the strict rule and the six 100-system model rows unless stated.
\begin{itemize}
\item \textbf{Equal budget, pooled.} Each system's baseline union has about 135 threats under the second judge (eight baselines) and 58 under GPT-5.4~mini (checklist and two templates). We cap it at 20 by taking threats in turn from each baseline in a fixed order, each in its own order, skipping duplicates (same name and components). The capped union covers 0.43 (0.49) of the expert lists with specificity $+$0.23 ($+$0.10). The six rows beat it by $+$0.29 to $+$0.35 ($+$0.31 to $+$0.41), every CI above zero, about as much as they beat the full union ($+$0.32 to $+$0.38; $+$0.30 to $+$0.40), because adding threats raises swap coverage as fast as own coverage. What changes is \emph{beyond}: 0.34--0.39 (0.27--0.34) of the expert list is reached by the model but not by the capped union, against 0.09--0.12 (0.13--0.18) for the full union.
\item \textbf{Equal budget, single lists.} A round-robin cap dilutes the strongest list with weaker ones, so we also cut every row, models and single baselines alike, to its first $k$ threats after judging. Under the second judge the best single baseline is B3 at every $k$ (specificity $+$0.19, $+$0.30, $+$0.37 and $+$0.41 at $k=5$, 10, 15 and 20), and the six rows beat it by $+$0.02 to $+$0.14, $+$0.05 to $+$0.17, $+$0.10 to $+$0.19 and $+$0.11 to $+$0.17 (CIs above zero for 5, 5, 6 and 6 rows). Under GPT-5.4~mini, which scored only the checklist and the two templates, the best single list is \emph{comp\_stride} ($+$0.12 to $+$0.30) and the margins are $+$0.05 to $+$0.23, all 24 CIs above zero. Cutting after judging approximates, but is not the same as, judging a $k$-item list.
\item \textbf{Mined-baseline leakage.} The random partner is in a training fold for 81 systems. Raw specificity with the partner held out against in training is $+$0.30 against $+$0.28 for B1 and $+$0.17/$+$0.20/$+$0.22 against $+$0.11/$+$0.21/$+$0.22 for B2 ($k=1,2,3$), every difference's CI including zero. But the 19 held-out systems also differ: \emph{comp\_stride} and B3, which cannot leak, score about 0.10 lower on them, while the models' mean specificity is the same ($+$0.563 against $+$0.566). We therefore take differences in differences against three controls. Against \emph{comp\_stride} and B3, B1 and B2 lose 0.09--0.16 of specificity when the partner is in training (B1 against \emph{comp\_stride}: $-$0.13 [$-$0.24, $-$0.01]), the direction leakage would produce. Against the six-model mean they lose $-$0.06 to $+$0.01, every CI including zero. The minimum detectable effect is about 0.16 for B1 and 0.21--0.24 for B2. The check is inconclusive: leakage of up to about 0.13 in B1's specificity is consistent with the data, which would overstate the models' margin over B1 ($+$0.24 to $+$0.31 on all 100 systems, $+$0.23 to $+$0.31 on the 19 held-out ones) by about that much. B3, which cannot leak, is the cleaner comparison.
\item \textbf{Judge choice in the CIs.} For each row and template, we resample systems and, for each resampled system, one of our two judges at random. The margins are $+$0.14 to $+$0.23 over \emph{comp\_stride} and $+$0.20 to $+$0.28 over \emph{checklist\_inst}; all 12 judge-choice CIs are above zero, and they are only slightly wider than the single-judge ones. This captures the choice between two fixed judges, not repeated draws from one.
\item \textbf{Cross-endpoint sensitivity of one judge.} Kimi~K3.1~Pro scored 70 pilot outputs (five rows) through both a paid endpoint and the NVIDIA endpoint. Per-output specificity differs between the two with mean $+$0.000 and standard deviation 0.137, against a spread of 0.42 across outputs, and row means over the shared systems differ by $-$0.05 to $+$0.06. For the one model row scored on all 20 systems by both endpoints (GLM-5.3), its margin over the checklist is $+$0.67 and $+$0.61 under the two endpoints and $+$0.64 [$+$0.46, $+$0.81] when the endpoint is resampled per system. The NVIDIA endpoint scored the templates but the paid endpoint did not, so there is no matched two-endpoint comparison for the template margins.
\item \textbf{Over-credit and credit precision by source and side.} Of human-rejected pairs, the second judge credits 3/10 template own and 0/10 template swap pairs, and 4/18 model own and 5/31 model swap pairs; the direct-API judge 6/10, 1/10, 2/12 and 6/21. The sample was drawn half judge-credited and half judge-rejected, pooled across own and swap, so these rates depend on that design. The quantity the design does estimate within each side is the share of judge-credited pairs that humans reject. For templates it is 3/6 [0.12, 0.88] own and 0/3 [0.00, 0.71] swap under the second judge, and 6/9 [0.30, 0.93] own and 1/4 [0.01, 0.81] swap under the direct-API judge (Clopper--Pearson 95\%). For model outputs it is 4/12 own and 5/11 swap, and 2/9 own and 6/9 swap. Both views suggest the judges inflate template specificity more than model specificity, but the intervals overlap widely, so this is indicative only.
\item \textbf{CNCF statistics.} Ten projects make per-row tests weak: the smallest attainable exact sign-flip $p$ is $2/1024$. Margins over \emph{CN stride} survive Holm correction within the 14 rows under both judges; margins over \emph{CN inst} survive for none (unadjusted: 1 and 8 of 14). Across all 56 tests per judge no row survives, which is a property of $n=10$, not of the effect sizes. Threat-weighted gaps, which pool expert threats across projects, are close to project-weighted ones, except \emph{CN inst} under GPT-5.4~mini ($-$0.09 to $+$0.26).
\item \textbf{H3 with all contrasts.} Including the four generators that ran only the planner, 1 of 40 generator--setup contrasts has a CI above zero and 5 below (\texttt{out/review\_stats.md}).
\item \textbf{Error-corrected coverage} was not computed, for the reasons in Appendix~\ref{app:humanlabels}: the labelled pairs are stratified on the judge's decision and labelled at the pair level, while coverage is a reference-level quantity. A correction needs labels sampled per reference threat.
\end{itemize}

\section{Agent setups: full table}\label{app:setups}
\paragraph{Vendor CLIs and per-component STRIDE.} We ran all three setups for the six vendor-CLI rows (Sonnet~5 and Haiku~4.5 through Claude Code, GPT-6.1 Sol through Codex, Gemini~4 Neon, Carbon and Argon through Antigravity) on the 20 pilot systems, scored by the second judge (Appendix Table~\ref{tab:setups2}). The result is the same. Under the strict rule, \emph{stride\_comp} changes \own{} coverage by $-$0.03 to $+$0.05 and specificity by $-$0.04 to $+$0.09, every CI including zero. The planner changes \own{} by $-$0.08 to $-$0.01. The critic lowers \own{} for the three Gemini~4 rows ($-$0.11 to $-$0.18, CIs below zero) and own@$k$ for four of six rows ($-$0.10 to $-$0.15). No setup raises strict specificity with a CI above zero; three setups from two models lower it (Sol's planner $-$0.07, Argon's planner and critic $-$0.10 and $-$0.12). Under the lenient rule the critic again raises specificity for some rows (Sonnet~5 $+$0.09, Sol $+$0.09, Argon $+$0.19; CIs above zero), consistent with the critique step removing generic threats. The one exception is outside any wrapper: GLM-5.3 through a plain API, whose planner raises strict \own{} coverage under both Kimi endpoints ($+$0.09 and $+$0.11, CIs above zero) but not under GPT-5.4~mini (Appendix~\ref{app:pilot}). GPT-5.4~mini through its direct API gives the same picture for the six vendor-CLI rows: no setup raises strict \own{} coverage with a CI above zero, the critic lowers it for the three Gemini~4 rows ($-$0.13 to $-$0.22), and one setup raises specificity (Neon's \emph{stride\_comp}, $+$0.10 [$+$0.01, $+$0.19]).

\begin{table}[H]
\centering\small
\caption{Agent setups vs single prompt, strict rule, ACSE-Eval. $\Delta$ = paired difference vs single prompt, with 95\% CI.}
\label{tab:setups}
\resizebox{\textwidth}{!}{%
\begin{tabular}{llrcccccc}
\toprule
Generator & Setup & $n$ & Own & Own@$k$ & Share & $\Delta$ own & $\Delta$ own@$k$ & $\Delta$ specificity \\
\midrule
Claude Sonnet 5 & planner & 20 & 0.70 & 0.40 & 0.70 & $-$0.01 [$-$0.12, +0.08] & $-$0.04 [$-$0.13, +0.04] & +0.02 [$-$0.07, +0.10] \\
Claude Sonnet 5 & critic & 20 & 0.64 & 0.32 & 0.81 & $-$0.08 [$-$0.18, +0.03] & $-$0.12 [$-$0.22, $-$0.01] & +0.04 [$-$0.08, +0.18] \\
GPT-6.1 Sol & planner & 20 & 0.68 & 0.27 & 0.70 & +0.07 [$-$0.02, +0.16] & $-$0.06 [$-$0.15, +0.02] & +0.01 [$-$0.10, +0.12] \\
GPT-6.1 Sol & critic & 20 & 0.64 & 0.26 & 0.75 & +0.02 [$-$0.05, +0.10] & $-$0.08 [$-$0.14, $-$0.02] & +0.01 [$-$0.06, +0.08] \\
Gemini 3.1 Pro & planner & 20 & 0.57 & 0.38 & 0.77 & $-$0.04 [$-$0.13, +0.05] & $-$0.04 [$-$0.14, +0.05] & $-$0.05 [$-$0.17, +0.06] \\
Gemini 3.1 Pro & critic & 17 & 0.42 & 0.36 & 0.90 & $-$0.16 [$-$0.26, $-$0.06] & $-$0.04 [$-$0.14, +0.05] & $-$0.08 [$-$0.19, +0.03] \\
Kimi K3 & planner & 20 & 0.73 & 0.40 & 0.65 & $-$0.04 [$-$0.11, +0.05] & +0.01 [$-$0.08, +0.10] & $-$0.05 [$-$0.16, +0.06] \\
Kimi K3 & critic & 19 & 0.66 & 0.21 & 0.73 & $-$0.10 [$-$0.19, $-$0.01] & $-$0.18 [$-$0.25, $-$0.09] & $-$0.03 [$-$0.12, +0.06] \\
Qwen3.8 Max & planner & 20 & 0.78 & 0.38 & 0.72 & +0.05 [$-$0.04, +0.14] & +0.00 [$-$0.10, +0.10] & +0.10 [$-$0.01, +0.22] \\
Qwen3.8 Max & critic & 20 & 0.68 & 0.26 & 0.70 & $-$0.05 [$-$0.13, +0.04] & $-$0.12 [$-$0.23, $-$0.02] & +0.02 [$-$0.09, +0.13] \\
GLM-5.3 & planner & 20 & 0.72 & 0.35 & 0.62 & $-$0.08 [$-$0.15, +0.00] & $-$0.10 [$-$0.21, +0.02] & $-$0.12 [$-$0.25, $-$0.01] \\
DeepSeek V4.1 Flash & planner & 20 & 0.71 & 0.34 & 0.67 & $-$0.05 [$-$0.14, +0.04] & $-$0.06 [$-$0.14, +0.02] & $-$0.06 [$-$0.17, +0.06] \\
GPT-5.4 mini & planner & 20 & 0.69 & 0.40 & 0.68 & +0.06 [$-$0.03, +0.15] & $-$0.06 [$-$0.15, +0.03] & +0.04 [$-$0.08, +0.15] \\
Claude Haiku 4.5 & planner & 20 & 0.59 & 0.31 & 0.61 & $-$0.12 [$-$0.23, $-$0.01] & $-$0.00 [$-$0.08, +0.07] & $-$0.10 [$-$0.23, +0.05] \\
\bottomrule
\end{tabular}}\\[2pt]
{\footnotesize The original CLI route closed before the critic was run for GLM-5.3, DeepSeek~V4.1~Flash, GPT-5.4~mini and Haiku~4.5, and before any \emph{stride\_comp} run; Table~\ref{tab:setups2} covers those setups through vendor CLIs.}
\end{table}

\begin{table}[H]
\centering\small
\caption{Agent setups through vendor CLIs vs the same row's single prompt (\emph{single} rows give the baseline), strict rule, second judge (Kimi~K3.1~Pro), 20 ACSE-Eval pilot systems.}
\label{tab:setups2}
\resizebox{\textwidth}{!}{%
\begin{tabular}{llrcccccc}
\toprule
Generator & Setup & $n$ & Own & Own@$k$ & Share & $\Delta$ own & $\Delta$ own@$k$ & $\Delta$ specificity \\
\midrule
Claude Sonnet 5 (Claude Code) & \emph{single} & 20 & 0.75 & 0.43 & 0.73 & -- & -- & -- \\
Claude Sonnet 5 (Claude Code) & planner & 20 & 0.74 & 0.41 & 0.80 & $-$0.01 [$-$0.07, +0.05] & $-$0.02 [$-$0.09, +0.04] & +0.05 [$-$0.06, +0.17] \\
Claude Sonnet 5 (Claude Code) & critic & 20 & 0.74 & 0.28 & 0.87 & $-$0.01 [$-$0.09, +0.07] & $-$0.15 [$-$0.22, $-$0.07] & +0.09 [$-$0.02, +0.24] \\
Claude Sonnet 5 (Claude Code) & stride\_comp & 20 & 0.73 & 0.32 & 0.87 & $-$0.02 [$-$0.07, +0.04] & $-$0.11 [$-$0.18, $-$0.04] & +0.09 [$-$0.03, +0.25] \\
Claude Haiku 4.5 (Claude Code) & \emph{single} & 20 & 0.69 & 0.35 & 0.70 & -- & -- & -- \\
Claude Haiku 4.5 (Claude Code) & planner & 20 & 0.64 & 0.32 & 0.74 & $-$0.05 [$-$0.10, +0.01] & $-$0.02 [$-$0.09, +0.04] & $-$0.00 [$-$0.08, +0.07] \\
Claude Haiku 4.5 (Claude Code) & critic & 20 & 0.64 & 0.21 & 0.71 & $-$0.05 [$-$0.13, +0.03] & $-$0.14 [$-$0.23, $-$0.04] & $-$0.03 [$-$0.12, +0.05] \\
Claude Haiku 4.5 (Claude Code) & stride\_comp & 20 & 0.66 & 0.33 & 0.81 & $-$0.03 [$-$0.11, +0.04] & $-$0.02 [$-$0.09, +0.06] & +0.05 [$-$0.03, +0.14] \\
GPT-6.1 Sol (Codex) & \emph{single} & 20 & 0.69 & 0.34 & 0.84 & -- & -- & -- \\
GPT-6.1 Sol (Codex) & planner & 20 & 0.68 & 0.31 & 0.74 & $-$0.01 [$-$0.07, +0.05] & $-$0.03 [$-$0.10, +0.03] & $-$0.07 [$-$0.13, $-$0.02] \\
GPT-6.1 Sol (Codex) & critic & 20 & 0.71 & 0.32 & 0.84 & +0.02 [$-$0.03, +0.06] & $-$0.03 [$-$0.08, +0.03] & +0.02 [$-$0.04, +0.08] \\
GPT-6.1 Sol (Codex) & stride\_comp & 20 & 0.73 & 0.36 & 0.85 & +0.04 [$-$0.06, +0.14] & +0.01 [$-$0.11, +0.12] & +0.04 [$-$0.05, +0.14] \\
Gemini 4 Neon (Antigravity) & \emph{single} & 20 & 0.76 & 0.44 & 0.73 & -- & -- & -- \\
Gemini 4 Neon (Antigravity) & planner & 20 & 0.72 & 0.45 & 0.78 & $-$0.04 [$-$0.13, +0.04] & +0.00 [$-$0.07, +0.08] & +0.01 [$-$0.05, +0.08] \\
Gemini 4 Neon (Antigravity) & critic & 20 & 0.65 & 0.35 & 0.77 & $-$0.11 [$-$0.18, $-$0.03] & $-$0.10 [$-$0.18, $-$0.02] & $-$0.05 [$-$0.16, +0.06] \\
Gemini 4 Neon (Antigravity) & stride\_comp & 20 & 0.76 & 0.37 & 0.76 & +0.00 [$-$0.07, +0.08] & $-$0.07 [$-$0.15, +0.01] & +0.03 [$-$0.07, +0.13] \\
Gemini 4 Carbon (Antigravity) & \emph{single} & 20 & 0.77 & 0.43 & 0.74 & -- & -- & -- \\
Gemini 4 Carbon (Antigravity) & planner & 20 & 0.69 & 0.41 & 0.82 & $-$0.08 [$-$0.20, +0.04] & $-$0.02 [$-$0.10, +0.05] & $-$0.00 [$-$0.13, +0.13] \\
Gemini 4 Carbon (Antigravity) & critic & 20 & 0.59 & 0.33 & 0.76 & $-$0.18 [$-$0.29, $-$0.05] & $-$0.10 [$-$0.21, +0.01] & $-$0.12 [$-$0.25, +0.02] \\
Gemini 4 Carbon (Antigravity) & stride\_comp & 20 & 0.75 & 0.40 & 0.70 & $-$0.02 [$-$0.14, +0.12] & $-$0.03 [$-$0.14, +0.07] & $-$0.04 [$-$0.19, +0.10] \\
Gemini 4 Argon (Antigravity) & \emph{single} & 20 & 0.74 & 0.42 & 0.84 & -- & -- & -- \\
Gemini 4 Argon (Antigravity) & planner & 20 & 0.68 & 0.36 & 0.76 & $-$0.05 [$-$0.11, +0.01] & $-$0.05 [$-$0.13, +0.03] & $-$0.10 [$-$0.17, $-$0.03] \\
Gemini 4 Argon (Antigravity) & critic & 20 & 0.58 & 0.30 & 0.86 & $-$0.16 [$-$0.21, $-$0.09] & $-$0.12 [$-$0.21, $-$0.03] & $-$0.12 [$-$0.20, $-$0.03] \\
Gemini 4 Argon (Antigravity) & stride\_comp & 20 & 0.79 & 0.40 & 0.75 & +0.05 [$-$0.00, +0.10] & $-$0.02 [$-$0.08, +0.06] & $-$0.03 [$-$0.11, +0.05] \\
\bottomrule
\end{tabular}}
\end{table}

\section{Model versions and access dates}\label{app:versions}
Identifiers are those passed to each interface. Dates are when outputs were written (UTC, 2026). The agent CLIs expose no seed or temperature control, so reruns may differ.
\begin{table}[H]
\centering\small
\caption{Generators and judges, with interfaces and access dates.}
\label{tab:versions}
\begin{tabular}{p{0.28\textwidth}p{0.36\textwidth}p{0.26\textwidth}}
\toprule
Role and interface & Model identifier(s) & Accessed \\
\midrule
Generators, one commercial agent CLI & claude-sonnet-5, claude-haiku-4-5-20251001, gpt-6.1-sol, gpt-5.4-mini, gemini-3.1-pro-preview, kimi-k3, qwen3.8-max, glm-5.3, deepseek-v4.1-flash & 19 Nov (ACSE-Eval pilot, probes, setups; CNCF) \\
Generators, Claude Code & claude-sonnet-5, claude-haiku-4-5-20251001 & 23 Nov (100 systems, CNCF); 24 Nov (setups); 7 Dec (CDK input, Sonnet only) \\
Generators, Codex & gpt-6.1-sol & 23 Nov (100 systems, CNCF); 24 Nov (setups); 7 Dec (perturbation test) \\
Generators, Antigravity (high reasoning) & gemini-4-neon, gemini-4-carbon, gemini-4-argon & 24--25 Nov \\
Generators, plain API, temperature 0 (Appendix~\ref{app:pilot}) & GLM-5.3, Qwen3.8-27B-FP8, DeepSeek-V4.1-Flash, Kimi-K3.1-Pro & 18 Nov (GLM-5.3 gap-fill 25 Nov) \\
Fixed checklist and component templates & deterministic, no model & 18--25 Nov \\
Per-service library; CNCF-native checklist and templates; pytm & deterministic; CNCF component names extracted by moonshotai/kimi-k3.1-pro (names only); pytm 1.4.1 & 6--7 Dec \\
\midrule
Primary judge, same agent CLI & gpt-5.4-mini, low reasoning effort & 19 Nov \\
Second judge, NVIDIA hosted API & moonshotai/kimi-k3.1-pro, reasoning off (also as the two-step judge) & 21--26 Nov; 5--8 Dec (later checks) \\
Third judge, direct API without an agent wrapper (served through Kaggle Benchmarks) & gpt-5.4-mini-2026-03-17, low reasoning effort & 24--26 Nov; 8 Dec (pytm, CNCF baselines) \\
Pilot judge, paid endpoint (Appendix~\ref{app:pilot}) & Kimi-K3.1-Pro, reasoning off & 18 Nov \\
Judges that failed validation & DeepSeek-V4.1-Flash; Qwen3.8-27B-FP8 (reasoning off); NDIF: gemma-4-26B-A4B-it, Qwen3-32B; NVIDIA: nemotron-3-ultra-550b-a55b, minimax-m3.1-flash (mistral-large-4-1t-a52b unserved) & 18 Nov; 6--7 Dec \\
\bottomrule
\end{tabular}
\end{table}

\paragraph{Pilot systems.} The 20 pilot systems are a random sample of the 100 (\texttt{src/run.py}, \texttt{systems(20)}, seed 0): biological-compute-platform, connected-vehicle-system, crm-system, efs-filesystem, flight-information-management, fraud-detection, healthcare-system, hpc-grid-system, kanban-board-system, ml-training-platform, multi-region-backup-archival, multi-region-dr-system, payroll-system, photo-sharing-app, push-notification-service, qa-chatbot, sandboxed-game-emulators, serverless-data-pipeline, virtual-waiting-room and voice-processing-system.

\paragraph{Incomplete judge replies.} A reference threat that the judge leaves out of its reply was counted as not covered. This happened only for the direct-API GPT-5.4~mini judge on CNCF: 2 of 777 strict and 9 of 777 lenient judgments, missing 11 and 22 reference decisions. Counting every missing decision as a match raises one row's \own{} coverage, or another row's swap coverage, by at most 0.024 (\texttt{out/missing\_decisions.md}), so it could move a specificity by at most that much in either direction; no conclusion changes. The other judges' replies have no missing decisions. The judge now retries an incomplete reply and records any references still missing.

\paragraph{When each result was produced.} The first version (18 November to 2 December 2026) contained the pipeline, the swap test, the checklist and component templates, both judges, the human labels and the CNCF set. During the Apart Research threat-modelling sprint (4--6 December) we analysed the mined baselines B1 and B2 for the first time; their outputs and judgments had been generated on 27 November. The per-service library B3 and the swap-partner re-draws followed on 7 December, reported as extra results to that sprint. In response to reviews (7--9 December) we added the budget curves, the CDK-input run, the CNCF-native baselines, pytm, the perturbation test and the two-step judge, on 11 December corrected the errors listed in the repository's \texttt{CHANGES.md}, and on 12 December added the single-list equal-budget comparison, the leakage difference in differences, the two-endpoint judge-noise estimate and the credit-precision intervals (Appendix~\ref{app:review2}). The release repository's git history records each step.

\section{Pilot with a different provider and judge}\label{app:pilot}
Four open-weight models (GLM-5.3, Qwen3.8-27B, DeepSeek~V4.1~Flash, Kimi~K3.1~Pro) were run through a plain OpenAI-compatible API at temperature 0 and judged by Kimi~K3.1~Pro.
\begin{itemize}
\item \textbf{Lenient:} own 0.81--0.87; specific share 0.10--0.18; checklist 0.85.
\item \textbf{Strict:} own 0.63--0.79; share 0.72--0.86; checklist 0.52; name only 0.54.
\item \textbf{Agent setups:} no setup raises strict specificity with a CI above zero ($\Delta$ $-$0.11 to $+$0.01), and the critic lowers own@$k$ (0.24--0.30 vs 0.34--0.41). Own coverage rises only for GLM-5.3's planner ($+$0.09 [$+$0.04, $+$0.14]); Kimi~K3.1~Pro's setups lower it ($-$0.02 to $-$0.11).
\item \textbf{GLM-5.3 gap fill.} GLM-5.3's critic and \emph{stride\_comp} first failed on most systems: its reasoning used the whole 16k-token budget and returned no answer. We re-ran the failed steps through a second provider (Nebius, same model), retrying a truncated answer once with a 32k-token budget, and reached 17/20 critic and 14/20 \emph{stride\_comp} systems; the rest stayed unparseable or stopped at our spending limit. Scored by Kimi~K3.1~Pro through NVIDIA, GLM-5.3's planner and \emph{stride\_comp} raise strict \own{} coverage ($+$0.11 [$+$0.06, $+$0.17] and $+$0.10 [$+$0.01, $+$0.20]; critic $+$0.07 [$-$0.02, $+$0.17]). The planner also raises specificity there ($+$0.12 [$+$0.06, $+$0.18]), but not under the pilot's Kimi endpoint ($+$0.01) or GPT-5.4~mini ($-$0.01), so we do not treat that gain as robust. Two further caveats apply to the gap-filled rows. They mix providers: the earlier steps (the critic's draft, \emph{stride\_comp}'s per-group passes) came from the original provider and the failed steps from Nebius. And paired deltas use only systems where the setup succeeded; the failures came from the model exhausting its reasoning budget, plausibly on harder systems, so dropping them may bias the deltas upward. We draw no conclusion from the critic and \emph{stride\_comp} rows. The planner row is unaffected: all 20 planner outputs came from the original provider.
\end{itemize}

\end{document}